\documentclass[reprint,superscriptaddress,amsmath,amssymb,aps,pra,showkeys]{revtex4-2}

\usepackage{graphicx}
\usepackage{dcolumn}
\usepackage{bm}
\usepackage{booktabs}
\usepackage{algpseudocode}
\usepackage{algorithm}
\usepackage{xcolor}
\usepackage{etoolbox}
\usepackage{braket}
\usepackage{nicefrac}

\newcommand{\algcomment}[1]{\hfill \textcolor{gray}{\scriptsize // #1}}

\usepackage{subcaption}
\usepackage[hidelinks]{hyperref}
\usepackage[capitalise, nameinlink, noabbrev]{cleveref}
\renewcommand*{\ref}{\cref}
\usepackage{orcidlink}
\begin{document}

\title{Variational Quantum Algorithms for Fluid Dynamic Problems with Unstructured Dense Operators and Efficient Upwind Schemes}

\author{Sergio Bengoechea\orcidlink{0009-0001-8205-5878}}
\email[Corresponding author: ]{sergio.bengoechea@tuhh.de}
\affiliation{
Institute for Fluid Dynamics and Ship Theory, \href{https://ror.org/04bs1pb34}{Hamburg University of Technology}, Hamburg D-21073, Germany.
}

\author{Paul Over\orcidlink{0000-0001-7436-5254}}
\affiliation{
Institute for Fluid Dynamics and Ship Theory, \href{https://ror.org/04bs1pb34}{Hamburg University of Technology}, Hamburg D-21073, Germany.
}

\author{Alexios A. Michailidis\orcidlink{0000-0002-8443-1064}}
\affiliation{
PlanQC GmbH, D-85748 Garching bei München, Germany
}

\author{Martin Kiffner\orcidlink{0000-0002-8321-6768}}
\affiliation{
PlanQC GmbH, D-85748 Garching bei München, Germany
}

\author{Thomas Rung\orcidlink{0000-0002-3454-1804}}
\affiliation{
Institute for Fluid Dynamics and Ship Theory, \href{https://ror.org/04bs1pb34}{Hamburg University of Technology}, Hamburg D-21073, Germany.
}

\date{\today}

\begin{abstract}
This article presents variational quantum algorithms for prototypical linear and nonlinear problems of computational fluid dynamics. 
For the linear case, a Hadamard-test-based protocol is applied to analyze the inviscid flow around an airfoil, modeled by the classical panel method. 
The framework is further extended to solve the nonlinear Burgers' equation using semi-implicit time integration. 
Spurious oscillations at high P\'eclet numbers are suppressed by efficiently incorporating upwind-biased discretization schemes for the convective term into the variational framework. 
The local flow direction required by these schemes is obtained by combining front-tracking with a measurement strategy that enables selective readouts at specific locations of the quantum register. 
As a result, neither full state tomography nor classical \texttt{min/max} operations are needed. 
In the presented methodology, operator learning techniques are used to obtain a shallow gate sequence that represents the resulting dense, non-unitary matrix. 
Additionally, the block encoding of non-unitary operators employs a single ancilla qubit that avoids post-selection and mid-circuit measurements within the Hadamard test.
In both applications, noise-free state-vector simulations agree with the classical reference solutions to relative errors of about $10^{-4}\,\%$. 
\end{abstract}


\maketitle

\section{Introduction}
\label{sec:intro}
Fluid dynamics is central to industry and academia, with applications ranging from large-scale engineering systems in transportation and energy conversion to microscale processes in chemical and biomedical flows. Resolving this wide disparity in spatial and temporal scales leads to computationally demanding and energy-intensive numerical simulations. As classical high-performance computing approaches its scaling limits, quantum computing has emerged as an active area of research~\cite{Cecile2026}, offering the potential to accelerate future Computational Fluid Dynamics (CFD) simulations~\cite{Nasa2030}.

However, current noisy intermediate-scale quantum computers suffer from hardware noise and short coherence times, which strongly restrict their practical use~\cite{Preskill2018}. To enable computations on such Quantum Computers (QCs) in the near term, Variational Quantum Algorithms (VQAs) based on a hybrid classical--quantum framework have been developed~\cite{Cerezo2021a}. In this framework, the target problem is reformulated as an optimization problem, in which the classical computer controls the optimization process, while the QC evaluates the corresponding cost function. Since VQAs employ shallow quantum circuits, they are comparatively robust against decoherence errors and noise. In addition, the hybrid configuration mitigates the general Input/Output (I/O) bottleneck of quantum computing~\cite{Jaksch2023}, encoding the input via the parameters of Parameterized Quantum Circuits (PQCs)~\cite{BravoPrieto2023}, and reducing the output measurement to a single ancilla qubit~\cite{Lubasch2020}. 

Existing VQA studies in CFD focus either on solver subroutines for Linear Systems of Equations (LSEs)~\cite{Demirdjian2022,Liu2022} or on the solution of discretized Partial Differential Equations (PDEs), covering from pure diffusion equations~\cite{Over2024a,Gubaev2026,Pool2026} to advection-diffusion transport equations~\cite{Bengoechea2025,Pool2024,Siegl2025}.

Within the quantum-enhanced LSE solvers, \citeauthor{Demirdjian2022}~\cite{Demirdjian2022} express a linearized form of the Burgers' equation as a finite sum of Pauli strings, which is then solved with the variational quantum linear solver of Ref.~\cite{BravoPrieto2023}. 
A different strategy is pursued by~\citeauthor{Kyriienko2021}~\cite{Kyriienko2021}, in which supersonic nozzle flows governed by the Navier--Stokes equations are solved by variationally training quantum neural networks. 

For more general transport equations, several works recast the initial--boundary value problem as a sequence of energy-minimization problems, one per time step.
This approach originates from \citeauthor{Sato2021}~\cite{Sato2021}, who propose a VQA composed of PQCs to solve the steady Poisson equation by minimizing the corresponding potential energy. 
The steady framework has been extended to time-dependent problems in Refs.~\cite{Leong2022,Leong2023,Leong2024,Over2024a,Bengoechea2025,Gubaev2026,Lu2026}. 
Among these, \citeauthor{Lu2026}~\cite{Lu2026} applied the Pauli decomposition of \citeauthor{Sato2021}~\cite{Sato2021} to quantum-enhance the finite element method for heat transfer problems with non-periodic boundary conditions.
\citeauthor{Over2024a}~\cite{Over2024a} incorporate arbitrary boundary conditions into an energy-minimization strategy for a Hadamard-test-based VQA by means of additional cost-function contributions. 
Extending this framework,~\citeauthor{Bengoechea2025}~\cite{Bengoechea2025} develop a VQA that addresses linear and nonlinear transport equations such as the heat, Burgers', and wave equations. 
This formulation supports the encoding of band matrices, spatially varying material properties, and higher-order upwind-biased discretization schemes through a mask-function formalism.
Through energy minimization,~\citeauthor{Gubaev2026}~\cite{Gubaev2026} solve the one-dimensional diffusion equation with space-dependent coefficients variationally, demonstrating an application to anion exchange across electrolyzer membranes.

An alternative class of VQAs minimizes the least-squares residual of the discretized problem. 
\citeauthor{Ingelmann2024}~\cite{Ingelmann2024} apply this strategy to the linear periodic advection--diffusion equation. 
\citeauthor{Siegl2025}~\cite{Siegl2025,Siegl2026} instead employ an overlap-based cost function and combine quantum-inspired programming, i.e., tensor networks, with mid-circuit measurements to represent a broad class of differential equations, including the linearized Euler and Burgers' equations. 
Using a space--time formulation, \citeauthor{Pool2024} obtain the entire temporal evolution of the linear diffusion equation~\cite{Pool2026} and the nonlinear Burgers' equation~\cite{Pool2024} with a single ground-state computation.

Despite the remarkable progress in applying quantum computing to CFD, an essential ingredient for making quantum algorithms competitive with classical approaches is still missing. 
Specifically, an efficient strategy for updating the upwind direction in convective transport with changing flow direction is lacking, since existing approaches require either full state tomography~\cite{Bengoechea2025} or classical reconstruction~\cite{Siegl2026} at every time step. 

The present work closes this gap by proposing a VQA framework that enables the efficient use of upwind-biased schemes. 
The novel technique is introduced to recover the local flow direction without the full state tomography employed in Ref.~\cite{Bengoechea2025} or the classical reconstruction based on tensor trains and quantum state measurements of Ref.~\cite{Siegl2026}. 
To this end, the zero-crossings of the solution, referred to as fronts in the following, are tracked in time. 
The flow direction is then updated only at these locations by combining the directional information of the previous time step with selective measurements of the quantum register. 
As a result, the solution does not need to be extracted from the PQC at each time step to perform the classical \texttt{min/max} operation of upwind-biased convective schemes~\cite{Bengoechea2025}, exponentially reducing the number of circuit evaluations. 

The VQA proposed in this investigation minimizes the least-squares residual of an LSE to solve prototypical linear and nonlinear CFD problems. 
To this end, the method relies on the Hadamard test to evaluate expectation values~\cite{Lubasch2020}. 
In contrast to Ref.~\cite{Bengoechea2025}, the present approach is not restricted to band matrices, as it employs the operator learning technique of Ref.~\cite{Over2026}, which encodes arbitrary dense and non-unitary operators into hardware-aware quantum circuits. 
Since the block encoding requires only a single ancilla qubit, the combination with the Hadamard test ensures an unconditional success probability. 
The proposed method is first demonstrated for the two-dimensional potential flow around an airfoil, using the classical panel method of \citeauthor{Hess1967}~\cite{Hess1967} adapted to the VQA framework. 
Subsequently, the method is applied to the nonlinear Burgers' equation, using multiple copies of the variational quantum states~\cite{Lubasch2020}. 
This serves as a proof of concept for the treatment of the nonlinear convective terms appearing in fluid mechanics.

The remainder of this article is organized as follows. 
A formal description of the problem is introduced in \cref{sec:Math}. 
\cref{sec:Quantum_Model} outlines the fundamentals of the quantum model employed. 
\Cref{sec:Panel_method} demonstrates the application of the proposed VQA for solving the LSE resulting from the classical panel method. 
The nonlinear Burgers' equation is discretized with an upwind scheme, which requires the front-tracking strategy presented in \cref{sec:Burgers}. 
\Cref{sec:Complexity} analyzes the method's complexity. 
Finally, \cref{sec:conclusions} summarizes the key aspects.

Throughout the manuscript, we adopt a \emph{big-endian} convention for all quantum state representations. 
Quantum circuits are emulated without noise using state-vector simulations. 
The absolute error between two vectors $a,b$ is measured as $\varepsilon = \|a-b\|_2$, while the relative deviation is given by $\epsilon = \|a-b\|_2/\|b\|_2$, where $\|\cdot\|_2$ is the $\ell_2$-norm. 
Normalized quantum states are denoted by lowercase Greek letters in Dirac notation. 
In this notation, the tensor product is indicated equivalently as $\ket{\xi \, \psi \, \zeta {\dots}} = \ket{\xi}\ket{\psi}\ket{\zeta} {\dots} = \ket{\xi} \otimes \ket{\psi} \otimes \ket{\zeta} \otimes {\dots}$. 
Matrices and quantum gates are represented by uppercase letters. 
Vectors are denoted by lowercase letters, and continuous vectors are additionally indicated as $\vec{\square}$. 

\section{Mathematical Formulation}
\label{sec:Math}
In the following, we consider a general linear system of the form $A\,x = b$, where $A \in \mathbb{C}^{N \times N}$ with $N \in \mathbb{N}$ is a nonsingular discrete operator of arbitrary structure, e.g., dense and non-symmetric, $x \in \mathbb{C}^{N}$ is the unknown vector, and $b \in \mathbb{C}^{N}$ is the given right-hand side.
For an implementation on quantum hardware using amplitude encoding, $n_\text{s} = \lceil\log_2 N\rceil$ qubits are at least required. 
Consequently, if $N$ is not a power of two, $A$, $b$, and $x$ must be embedded into a space of dimension $2^{n_\text{s}}$, where the additional entries of $b$ and $x$ are set to zero and $A$ is padded with an identity block to preserve the nonsingularity. 
Classically, such LSE are solved with direct (e.g., LU decomposition) or iterative (e.g., Gauss--Seidel) solvers~\cite{Grossmann2007}. 
Instead, we employ a variational approach formulated as a least-squares problem for the residual $r(x)\!=\!A \, x - b$.
Using the conjugate transpose $r(x)^\dagger$, the linear system can be rewritten as 
\begin{equation}
    r(x)^\dagger\, r(x) \overset{!}{=} 0 \,.
    \label{eq:problem_residual}
\end{equation}
The variational \cref{eq:problem_residual} can be expressed with the objective function
\begin{equation}
    J(x) := r(x)^\dagger\, r(x) = \big\|r(x)\big\|^2_2  \,. 
    \label{eq:Objective}
\end{equation}
This least-squares formulation is required for non-Hermitian or non-positive definite operators where no Ritz-type energy minimization principle exists \cite{Grossmann2007,Bengoechea2025}.
Note that the first-order optimality condition of \cref{eq:Objective} is equivalent to the normal equation $A^\dagger A\, x = A^\dagger b$, whose operator $A^\dagger A$ is Hermitian and, for nonsingular $A$, positive definite. 
This formulation comes at the price of a squared condition number $\kappa_2(A^\dagger A) = \kappa_2(A)^2$, where $\kappa_2$ denotes the condition number in the $\ell_2$-norm. 

To represent $x$ on a QC, the vector is parameterized by the control parameters $\lambda = (\lambda_0, \lambda_1, \dots, \lambda_{N_\text{c}}) \in \mathbb{R}^{N_\text{c}+1}$, where the scaling parameter $\lambda_0$ encodes the norm of $x$. 
This mapping is defined by the ansatz $x: \mathbb{R}^{N_\text{c}+1} \to \mathbb{C}^{N}$, $\lambda \mapsto x(\lambda)$, which is specified in \cref{sec:Quantum_Model}. 
Substituting the ansatz into \cref{eq:Objective} results in the optimization problem 
\begin{equation}
    \min\limits_{\lambda} J(\lambda) := \big\|r\big( x(\lambda) \big)\big\|^2_2 \,. 
    \label{eq:Optimization_Problem}
\end{equation}
The global minimizer $\lambda_\text{opt}$ of \cref{eq:Optimization_Problem} gives the solution $x_\text{opt}$ to \cref{eq:problem_residual}, only if the ansatz can represent the exact solution of the LSE, whereas any other solutions are approximations.

\section{Quantum Implementation}
\label{sec:Quantum_Model}
\begin{figure}[bp]
    \centering
    \resizebox{0.48\textwidth}{!}{\raisebox{-81.8224pt}{\includegraphics{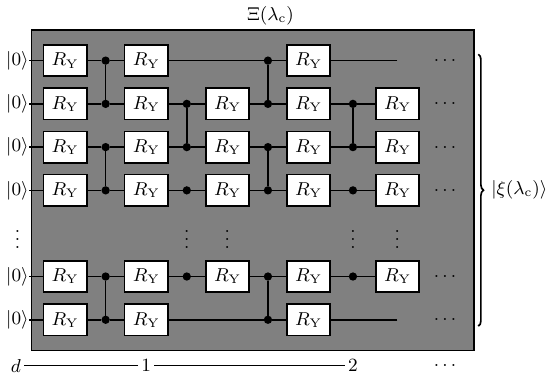}}}
    \caption{Brick-layer ansatz $\Xi(\lambda_\text{c})$ of Ref.~\cite{BravoPrieto2023} with circuit depth $d$, consisting of $R_\text{Y}$ and controlled-Z gates. Each rotation $R_\text{Y}(\lambda_m)=\exp(-\hat{\imath}\,\lambda_m\,\text{Y}/2)$ with the imaginary unit $\hat{\imath}$ and the Y-gate is parameterized by one component $\lambda_m$ of the control $\lambda_\text{c}$.}
    \label{fig:ansatz}
\end{figure}

The state space of a quantum register with $n_\text{q}$ qubits is the complex Hilbert space $\mathbb{C}^{2^{n_\text{q}}}$, spanned by the orthonormal computational basis formed through tensor products of the single-qubit basis states $\ket{0} = (1,0)^\text{T}$ and $\ket{1}= (0,1)^\text{T}$~\cite{Nielsen2010}. 
The $j$-th basis state corresponds to the binary encoding of $j$, i.e., $e_j = \ket{\text{bin}(j)}$ under the \emph{big-endian} convention, e.g., $e_{0} = \ket{0}\otimes\dots\otimes\ket{0}\otimes\ket{0}$ or $e_{1} = \ket{0}\otimes\dots\otimes\ket{0}\otimes\ket{1}$. 
This formalism enables amplitude encoding, i.e., the representation of normalized discrete vectors by the amplitudes $\xi_j \in \mathbb{C}$ of the quantum state 
\begin{equation}
    \ket{\xi} = \sum_{j=0}^{2^{n_\text{q}}-1} \xi_j \ket{\text{bin}(j)} \,,
    \label{eq:Amp_enco}
\end{equation}
where $|\xi_j|^2$ is the probability of measuring the basis state $e_j$. 
Since these probabilities $|\xi_j|^2$ must add to one, the amplitudes $\xi_j$ satisfy the normalization condition~\cite{Nielsen2010}
\begin{equation}
    \sum_{j=0}^{2^{n_\text{q}}-1} | \xi_j |^2 = 1 \, .
    \label{eq:partition_of_unity} 
\end{equation}
Therefore, non-normalized vectors are represented with its $\ell_2$-norm and a quantum state, e.g., $x = \lambda_0 \ket{\xi}$ with $\lambda_0 = \|x\|_2$. 
Several strategies exist to prepare quantum states with the prescribed amplitudes $\xi_j$, e.g., optimization-based~\cite{Shirakawa2024}, divide-and-conquer~\cite{Esmaeilifar2024,Gubaev2026}, analytical~\cite{An2023}, tensor-network methods~\cite{Lubasch2020,Ran2020,Zhou2021,Szoldra2026}, or trained PQCs~\cite{Over2024a,Bengoechea2025}. 
Unless stated otherwise, PQCs are used in this work. 
Accordingly, an arbitrary vector is prepared as the parameterized state $x = \lambda_0\ket{\xi(\lambda_1,\dots,\lambda_{N_\text{c}})}$, where $\lambda_\text{c}:=(\lambda_1,\dots,\lambda_{N_\text{c}}) \in \mathbb{R}^{N_\text{c}}$ are the $N_\text{c}$ control parameters of the PQC, i.e., the ansatz mentioned in \cref{sec:Math}. 
Specifically, we employ the hardware-efficient ansatz of Ref.~\cite{BravoPrieto2023} shown in \cref{fig:ansatz}, which consists of $R_\text{Y}$ rotations and controlled-Z gates and yields real-valued amplitudes, consistent with the real-valued problems considered here. 
The number of parameters $N_\text{c}$ is chosen independently for each case in \cref{sec:Panel_method,sec:Burgers}. 
\medskip

To implement non-unitary discrete operators on a QC, a preceding block-encoding step is required~\cite{Camps2024}. 
This unitarization of the operator can be achieved by extending the Hilbert space with a single ancilla qubit \cite{Over2026}. 
However, the embedding in a larger space will reduce the conditional probability of success \cite{Bengoechea2026,Over2024b}. 
A block encoding of the non-unitary operator $A$ has the general form 
\begin{equation}
        U_A = \begin{bmatrix}
                    A/\alpha    &   \ast \\ 
                    \ast          &   \ast 
                \end{bmatrix} \,,
        \label{eq:block_encoding}
\end{equation}
where the subnormalization factor $\alpha \ge \|A\|_2$ ensures that the largest singular value of the encoded subblock $A/\alpha$ does not exceed one, which is necessary for $U_A$ to be unitary~\cite{Bengoechea2026}. 
The remaining subblocks, denoted by ($\ast$), can be constructed analytically~\cite{Camps2024} or numerically~\cite{Lin2021,Brearly2024,Over2024b}. 
Their explicit form is omitted here for clarity.

To obtain a compact and hardware-aware circuit representation of the block encoding $U_A$ with a single ancilla qubit ($n_\text{a}=1$), we employ the operator learning framework of \citeauthor{Over2026}~\cite{Over2026}. 
In this approach, the block encoding is represented by a circuit of multiple layers of generic unitary gates, whose qubit supports follow a user-specified connectivity list and can thus be adapted to the target hardware. 
The generic gates are trained classically by minimizing the Frobenius norm of the residual between $A$ and the respective subblock (cf. \cref{eq:block_encoding}), using automatic differentiation, an SVD-based retraction onto the unitary manifold, and an analytically determined optimal subnormalization factor $\alpha$. 
Interested readers are refer to Ref.~\cite{Over2026} for further details. 
We assume that this learning method is successfully applied to derive accurate circuit representations of the discrete operators used in \cref{sec:Panel_method,sec:Burgers}.

Given the ansatz for state preparation and the compact gate-level representations of the operators~\cite{Over2026}, both are integrated within a Hadamard-test-based VQA~\cite{Bengoechea2025} to solve the minimization problem in \cref{eq:Optimization_Problem}. 
The gradient of $J$ required by the optimizer is computed with a combination of analytical and numerical approaches. 
For the quadratic terms of $J$, the ansatz $\Xi(\lambda_\text{c})$ acts directly on the register, so that each rotation gate is generated by an operator with the two eigenvalues $\pm 1/2$. 
As a result, the corresponding derivatives can be evaluated exactly with the parameter-shift rule~\cite{Schuld2019}. 
In contrast, the derivatives for the linear terms (state overlaps) are approximated by second-order central finite differences. 
Since the block encodings use only a single ancilla qubit initialized in $\ket{0}$, it eliminates the need for mid-circuit measurements~\cite{Siegl2025,Siegl2026} and post-selection~\cite{Bengoechea2026}, thus making every circuit evaluation successful, cf.~\cref{sec:Panel_method}.

\section{Variational Quantum Solution to the Panel Method}
\label{sec:Panel_method}
\begin{figure}[tbp]
    \centering
    \includegraphics[width=0.43\textwidth]{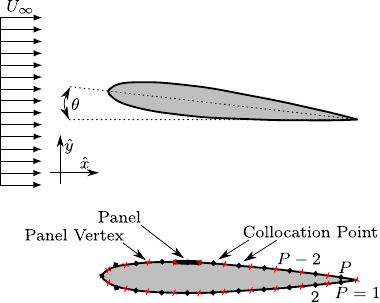}
    \caption{NACA 0012 airfoil subjected to a free-stream velocity $U_{\infty}$ at an AoA $\theta$ (top). 
    Discretization of the contour into $P$ panels with collocation points at the panel centers (bottom).}
    \label{fig:panel}
\end{figure}

We consider the steady flow around a two-dimensional NACA 0012 airfoil subjected to a uniform free-stream velocity $U_\infty$ at an Angle of Attack (AoA) $\theta$, see~\cref{fig:panel}. 
The flow is modeled as an inviscid potential flow, which assumes an incompressible fluid ($\nabla \cdot \vec{U} = 0$) and an irrotational ($\nabla \times \vec{U}=0$) velocity field. 
Irrotationality implies that the velocity can be expressed as the gradient of a scalar potential $\phi$, i.e., $\vec{U}=\nabla \phi$, and the mass conservation for an incompressible fluid then requires $\phi$ to satisfy the Laplace equation $\Delta \phi=0$. 
Due to the linearity of this differential equation, arbitrary flow configurations can be constructed by superposing elementary solutions. 
The ~\citeauthor{Hess1967} panel method~\cite{Hess1967} exploits this property by decomposing the flow field into contributions from the uniform free stream, source distributions of strength $q_i$ ($i=1,\dots,P$) on a sequence of $P$ panels that represent the body surface, and a vortex distribution of strength $\gamma$ to satisfy the Kutta condition~\cite{Batchelor2000}. 
The latter constraint requires equal tangential velocities on the two panels adjacent to the trailing edge, forcing the flow to leave the trailing edge smoothly. 
Note that the vortex strength $\gamma$ is assumed to be constant over the entire airfoil, whereas the source strength $q_i$ varies across panels. 
The airfoil contour is discretized into $P$ panels with a collocation point at the center of each panel, cf.~\cref{fig:panel}. 
To ensure impermeable boundary conditions, the zero-normal-velocity condition $\vec{U}_i\cdot \vec{n}_i=0$ is enforced at each collocation point, where $\vec{U}_i$ denotes the total velocity ($U_\infty+\vec{u}_i$), with $\vec{u}_i$ the velocity induced by all sources and the vortex, and $\vec{n}_i$ the outward unit normal. 
These $P$ conditions are complemented by the discrete Kutta condition. 
The resulting LSE $A\,x = b$ comprises $P+1$ equations for the $P+1$ unknowns, viz. 
\begin{equation}
    \sum_{i=1}^{P} a_{ji}\, q_i + a_{j(P+1)}\, \gamma = b_j \,, \quad j=1,\dots,P+1 \,. 
    \label{eq:LSE_panel}
\end{equation}
Here, $x = (q_1, \dots, q_P, \gamma)^\text{T} \in \mathbb{R}^{P+1}$ contains the unknown strengths~[m/s], the right-hand side $b \in \mathbb{R}^{P+1}$ accounts for the influence of the free-stream velocity $U_\infty$ at the collocation points, and the coefficient matrix $A \in \mathbb{R}^{(P+1) \times (P+1)}$ encodes the geometric configuration of the panels and their source and vortex interactions. 
Finally, the pressure $p$ along the airfoil surface is recovered in a post-processing step from Bernoulli's equation, which, for steady, incompressible, and irrotational flows, holds throughout the flow field. This yields the non-dimensional pressure coefficient $c_\text{p} = (p-p_\infty)/(0.5 \, \rho \, U_\infty^2) = 1 - (|\vec{U}|/U_\infty)^2$ displayed in \cref{fig:cp}. 

\subsection{Test Case and Numerical Setup}
\begin{figure}[htbp]
    \centering
    \includegraphics{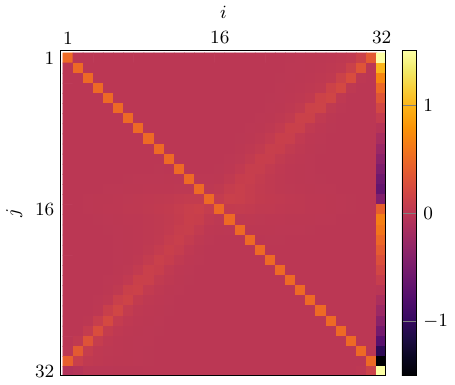}
    \caption{Entries $a_{ji}$ of the dense, non-symmetric operator $A\in\mathbb{R}^{(P+1)\times(P+1)}$ of the panel method for the NACA~0012 airfoil at $\theta=5^\circ$ with $P+1=32$.}
    \label{fig:PanelReference}
\end{figure}

The considered discretization uses $P=31$ panels, $16$ on the upper (suction) side and $15$ on the lower (pressure) side of the airfoil, such that the LSE has $P+1=32=2^5$ unknowns and can be encoded on $n_\text{s}=5$ qubits without padding. 
The AoA is set to $\theta = 5^\circ$ to break the symmetry of the flow around the NACA 0012 profile, which results in a nonzero lift. 
The resulting dense, non-symmetric, and non-unitary matrix $A$ is displayed in \cref{fig:PanelReference}. 

\begin{figure}[tbp]
    \centering
        \captionsetup[subfigure]{position=top, justification=raggedright, singlelinecheck=false, skip=2pt}
    \begin{subfigure}[b]{0.50\textwidth}
        \centering
        \caption{}
        \raisebox{-62.41286pt}{\includegraphics{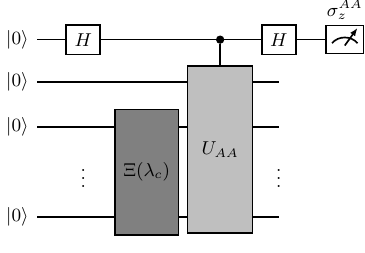}}
        \label{fig:PanelCircuit_Square}
    \end{subfigure}
    \begin{subfigure}[b]{0.50\textwidth}
        \centering
        \caption{}
        \raisebox{-62.4462pt}{\includegraphics{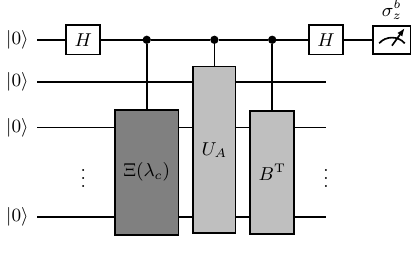}}
        \label{fig:PanelCircuit_Overlap}
    \end{subfigure}
    \caption{Hadamard test circuits to evaluate the expectation values (\subref{fig:PanelCircuit_Square}) $\sigma_{z}^{AA}$ and (\subref{fig:PanelCircuit_Overlap}) $\sigma_{z}^{b}$, corresponding to the terms $x^\text{T}A^\text{T}A\,x$ and $b^\text{T}A\,x$ in \cref{eq:J_panel}. 
    The top qubit is the ancilla of the Hadamard test, the second qubit the block-encoding ancilla, and the remaining $n_\text{s}$ qubits form the system register.}
    \label{fig:PanelCircuits}
\end{figure}

To solve this problem variationally, the framework introduced in \cref{sec:Math} is employed. 
For the real-valued systems, the cost function of \cref{eq:Objective} reads 
\begin{equation}
    J(x) = \big\| A \, x - b \big\|_2^2 = x^\text{T} A^\text{T} A \, x - 2\, b^\text{T} A \, x + b^\text{T} b \,. 
    \label{eq:J_panel}
\end{equation}
Only the quadratic term $x^\text{T} A^\text{T} A \, x$ and the linear term $b^\text{T} A \, x$ are evaluated with the Hadamard test~\cite{Over2024a,Bengoechea2025}. 
Writing the right-hand side as $b = \lambda_{0_b} \ket{\beta}$, with the normalized quantum state $\ket{\beta}$ and its $\ell_2$-norm $\lambda_{0_b} = \|b\|_2$, the constant offset reduces to $b^\text{T}b=\lambda_{0_b}^2\braket{\beta|\beta}=\lambda_{0_b}^2$. 
Since this term does not depend on $x$, it does not affect the minimization and it can be added classically only when the absolute value of $J$ is required.
Note that the linear term, i.e., the state overlap $\bra{\beta} A/\alpha_A \ket{\xi}$, can be recast as the expectation value of a unitary operator w.r.t. $\ket{0}$, which enables its estimation via a Hadamard test. 
For dense matrices such as $A$ and $A^\text{T}A$, the decomposition in diagonals presented in Ref.~\cite{Bengoechea2025} would introduce $2(P+1)-1 = 63$ cost-function contributions. 
Instead, we employ the operator-learning method of Ref.~\cite{Over2026}, which is not restricted to band matrices. 
For example, this general approach provides an efficient and accurate gate-level representation of $A$ with a maximum absolute error of the order of $10^{-10}$~\cite{Over2026}. 
A total of $n_\text{q}=6$ qubits are employed with $n_\text{s} = 5$ system qubits and a single ancilla qubit ($n_\text{a} = 1$) for the block encoding. 
These are complemented by the ancilla qubit of the Hadamard test, cf. \cref{fig:PanelCircuits}. 
Since the input state $\ket{\xi}$ is extended to $\ket{0} \otimes \ket{\xi}$, the Hadamard test directly delivers the expectation value $\sigma_{z}$ for the upper-left block of the block encoding, cf.~\cref{eq:block_encoding}. 
Hence, no post-selection on the block-encoding ancilla is required and the success probability is unity. However, the sampling cost for estimating $\sigma_z$ to a given precision will scale with $\alpha^2$.

To illustrate this, the block encodings of $A$ and $A^\text{T}A$, denoted by $U_A$ and $U_{AA}$ with the subnormalization factors $\alpha_A$ and $\alpha_{AA}$, are constructed according to \cref{eq:block_encoding}. 
Furthermore, the gate $B$ prepares the quantum state encoding the right-hand side of the LSE, i.e.,~$\ket{\beta} = B\ket{0}$. 
Specifically, we obtain the expectation values
\begin{equation}
\begin{aligned}
    \sigma_{z}^{b} &= \bra{0}\bra{0}^{\otimes n_\text{s}} (I \otimes B^\text{T})\, U_A \,(I \otimes \Xi) \ket{0}\ket{0}^{\otimes n_\text{s}} \\ &= \bra{0\,\beta} U_A \ket{0\,\xi} = \bra{\beta} A/\alpha_A \ket{\xi} \, \text{ and} \,, \\
    \sigma_{z}^{AA} &= \bra{0\,\xi} U_{AA} \ket{0\,\xi} = \bra{\xi} A^\text{T}A/\alpha_{AA} \ket{\xi} \,,
\end{aligned}
\label{eq:sigma_panel}
\end{equation}
in which the undesired subblock contributions ($\ast$) of the block encodings vanish without mid-circuit measurements \cite{Siegl2025,Siegl2026}. 
With $x = \lambda_{0_x} \ket{\xi}$, the cost-function terms in \cref{eq:J_panel} follow from the expectation values as $x^\text{T} A^\text{T} A \, x = \lambda_{0_x}^2 \, \alpha_{AA} \, \sigma_{z}^{AA}$ and $b^\text{T} A \, x = \lambda_{0_b} \, \lambda_{0_x} \, \alpha_A \, \sigma_{z}^{b}$. 
The corresponding quantum circuits used to evaluate $\sigma_{z}^{AA}$ and $\sigma_{z}^{b}$ are shown in~\cref{fig:PanelCircuits}. 
The circuits consist of Hadamard gates $H$ acting on the upper ancilla (top wire), the real-valued ansatz $\Xi$ (see \cref{fig:ansatz}), the learned block encodings $U_{AA}$ and $U_A$, and the state-preparation gate $B^\text{T}$. 

For the solutions of the minimization problem~(\cref{eq:Optimization_Problem}) and the LSE~(\cref{eq:LSE_panel}) to coincide, the variational approach must identify the global minimum of a non-convex optimization landscape, that is characterized by local minima and barren plateaus~\cite{Cerezo2021b}. 
As a result, the computational effort required to obtain an accurate solution can scale unfavorably with the system size, potentially limiting any practical quantum advantage~\cite{Ragone2023}. 
To mitigate this issue, we employ a hierarchical learning strategy in which different length scales are optimized sequentially~\cite{Gharibyan2024}. 
Similar to a multi-grid method~\cite{Press2007}, the optimization starts from the coarse representation on the most significant qubits and successively adds finer scales. 
In particular, we construct a hierarchical grouping of the $n_\text{s}$ qubits by forming contiguous subsets of increasing size $k \in \{1, \dots, n_\text{s} \}$, with $1$ denoting the most significant qubit. 
At hierarchy level $k$, we define the sliding windows $S^{(k)}_l = \{ l, l+1, \dots, l+k-1 \}$ for $l = 1, \dots, n_\text{s}-k+1$.
This generates a sequence of overlapping contiguous windows such that level $k=1$ contains the single qubits $S^{(1)}_1 = \{1\}$, $S^{(1)}_2 = \{2\}$, $\dots$; level $k=2$ the two-qubit pairs $S^{(2)}_1 = \{1,2\}$, $S^{(2)}_2 = \{2,3\}$, $\dots$; $k=3$ the three-qubit triplets $S^{(3)}_1 = \{1,2,3\}$, $S^{(3)}_2 = \{2,3,4\}$, $\dots$, up to level $k=n_\text{s}$ with the single window $S^{(n_\text{s})}_1 = \{1, \dots, n_\text{s}\}$ covering the full register. 
In total, the hierarchy contains $\sum_{k=1}^{n_\text{s}} (n_\text{s}-k+1) = n_\text{s}(n_\text{s}+1)/2$ windows, i.e., $15$ optimization stages for $n_\text{s}=5$ as outlined by the vertical dashed lines in \cref{fig:J_convergence}. 
In each stage, only the parameters of the ansatz gates acting on the qubits of the $l$-th window are optimized, while all remaining parameters are kept fixed.

The ansatz $\Xi$ has a depth of $d=5$, resulting in $N_\text{c} = 50$ parameters. 
The parameters for $k=1$ are initialized randomly from a continuous uniform distribution on $[0, 4\pi)$, while parameters that have not yet been optimized are set to zero, such that the corresponding $R_\text{Y}$ gates of the ansatz in \cref{fig:ansatz} act as identities. 
In each subsequent stage, the previously optimized parameters serve as the initial guess. 
The parameters of each sliding window $S^{(k)}_l$ are trained sequentially with the quasi-Newton L-BFGS-B method of the SciPy library~\cite{Virtanen2020}, using at most $\texttt{maxiter} = 4000$ iterations per window. 
The central finite differences approximating the gradient of the linear term in \cref{eq:J_panel} employ a step size of $h = 10^{-3}$. 
The optimization is considered converged when a tolerance of $\texttt{tol} = 10^{-10}$ for both the reduction of $J$ and the norm of its gradient is reached. 
To further improve convergence toward a stationary point, the final optimization over the full window $S^{(n_\text{s})}_1=\{1,2,3,\dots,n_\text{s}\}$ is restarted with $h = 2\cdot10^{-6}$ and $\texttt{tol} = 10^{-12}$. 
The obtained final cost-function value of $J = 8.2 \cdot 10^{-12}$ corresponds to a reduction of approximately $12$ orders of magnitude relative to the initial value, cf.~\cref{fig:J_convergence}.

\subsection{Results}
\begin{figure}[htbp]
    \centering
    \captionsetup[subfigure]{position=top, justification=raggedright, singlelinecheck=false, skip=2pt}
    \begin{subfigure}[t]{\linewidth}
        \caption{}
        \raggedleft
        \hspace*{-48.52731pt}\includegraphics{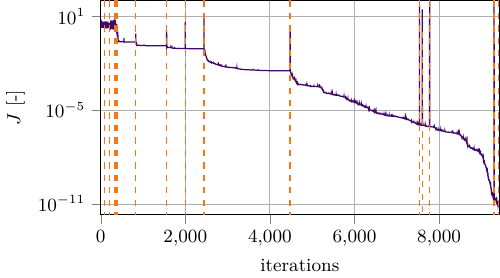}\hspace*{-0.2pt}\hspace*{0.5cm}
        \label{fig:J_convergence}
    \end{subfigure}
    \begin{subfigure}[t]{\linewidth}
        \caption{}
        \raggedleft
        \hspace*{-37.48581pt}\includegraphics{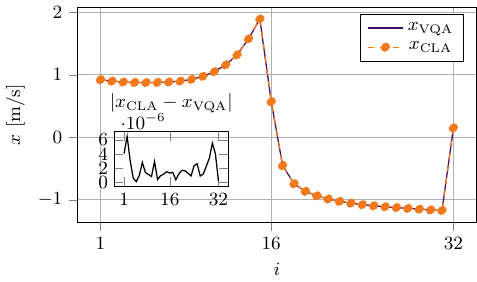}\hspace*{-0.2pt}\hspace*{-0.2cm}
        \label{fig:x_solution}
    \end{subfigure}
    \begin{subfigure}[t]{\linewidth}
        \caption{}
        \raggedleft
        \hspace*{-37.48581pt}\includegraphics{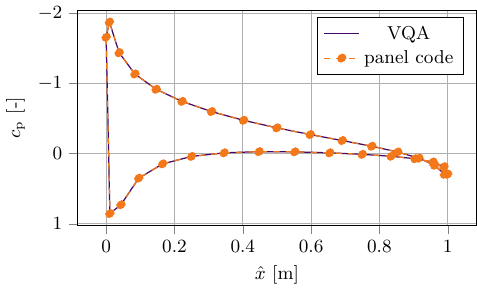}\hspace*{-0.2pt}\hspace*{0.5cm}
        \label{fig:cp}
    \end{subfigure}
    \caption{Results of the VQA for the panel method. 
    (\subref{fig:J_convergence}) Convergence of the cost function $J$, vertical dashed lines mark the transitions between the hierarchical stages. 
    (\subref{fig:x_solution}) Strengths $x$~[m/s] obtained with the VQA and the classical LU solver, where $i=1,\dots,31$ are the source strengths $q_i$ and $i=32$ is the vortex strength $\gamma$. The inset shows the deviation between both solutions. 
    (\subref{fig:cp}) Pressure coefficient $c_\text{p}$~[-] along the airfoil contour.}
    \label{fig:panel_results}
\end{figure}

\Cref{fig:x_solution} compares the source strengths ($i=1,\dots,31$) and the vortex strength ($i=32$) in $x$~[m/s] obtained with the VQA and with a classical direct solver based on LU decomposition. 
Both solutions are in excellent agreement, with a deviation of $\varepsilon = 1.4 \cdot 10^{-5}$~[m/s], corresponding to a relative deviation of $\epsilon = 2.3 \cdot 10^{-6}$. 
The same agreement is observed for the pressure coefficient $c_\text{p}$~[-] along the airfoil contour in \cref{fig:cp}, where the two distributions differ by $\varepsilon = 1.9 \cdot 10^{-5}$ and $\epsilon = 5.1 \cdot 10^{-6}$. 

\begin{figure*}[htbp]
    \centering
    \captionsetup[subfigure]{position=top, justification=raggedright,
                             singlelinecheck=false, skip=2pt}
    \begin{subfigure}[t]{0.49\textwidth}
        \centering
        \caption{}
        \resizebox{\linewidth}{!}{\includegraphics{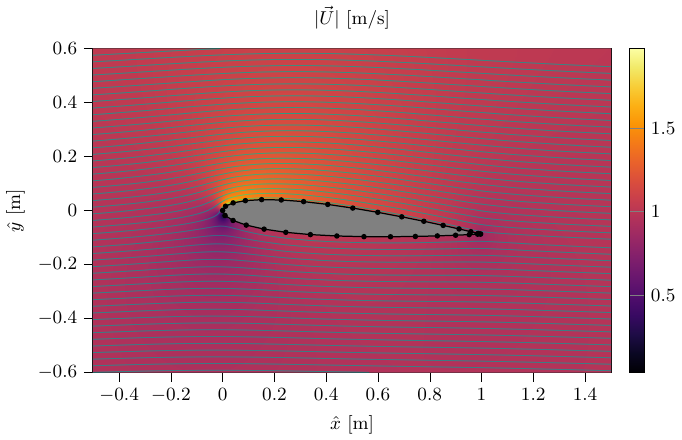}}
        \label{fig:Umag_potential}
    \end{subfigure}
    \hfill
    \begin{subfigure}[t]{0.49\textwidth}
        \centering
        \caption{}
        \resizebox{\linewidth}{!}{\includegraphics{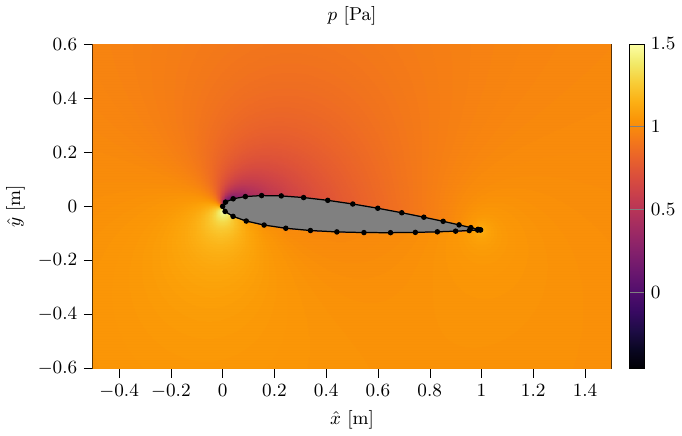}}
        \label{fig:p_potential}
    \end{subfigure}
    \caption{Potential flow around the NACA~0012 airfoil at $\theta=5^\circ$ obtained from the VQA solution. 
    (\subref{fig:Umag_potential}) Velocity magnitude $|\vec{U}|$~[m/s] with streamlines and 
    (\subref{fig:p_potential}) pressure field $p$~[Pa] for $U_\infty = 1$~[m/s], $\rho = 1$~[kg/m$^3$], and $p_\infty=1$~[Pa].}
    \label{fig:potential_results}
\end{figure*}

For completeness, \cref{fig:potential_results} shows the velocity magnitude $|\vec{U}|$~[m/s] with streamlines and the pressure field $p$~[Pa] in the $\hat{x}$--$\hat{y}$ plane, both reconstructed from the VQA solution. 
These result were obtained for a free-stream velocity $U_\infty = 1$~[m/s], a density $\rho = 1$~[kg/m$^3$], and the reference pressure $p_\infty = 1$~[Pa]. 

\section{Variational Quantum Algorithm for the Burgers' Equation}
\label{sec:Burgers}
In this section, the proposed VQA is extended to treat convection, i.e., the nonlinear transport of momentum that is characteristic of fluid flows. 
To this end, we consider the one-dimensional viscous Burgers' equation on the periodic domain $\Omega = [0,1]$, viz.
\begin{equation}
    \begin{aligned}
    \frac{\partial u}{\partial t} + u \frac{\partial u}{\partial \hat{x}} &= \nu \frac{\partial^2 u}{\partial \hat{x}^2} && \text{in} \quad \Omega \times (0,T] \,, \\
    u(0,t) = u(1,t) \, , \, \frac{\partial u}{\partial \hat{x}}(0,t) & = \frac{\partial u}{\partial \hat{x}}(1,t)     && \text{for} \quad t \in [0,T] \,, \\
     u(\hat{x},0) &= u_0(\hat{x}) &&\text{in} \quad \Omega \,.
    \end{aligned}
    \label{eq:Burgers_PDE}
\end{equation}
Here, $u$~[m/s] denotes the velocity, $t$~[s] the time, $\hat{x}$~[m] the spatial coordinate, $\nu$~[m$^2$/s] the kinematic viscosity, $u_0$~[m/s] the initial velocity profile, and $T$~[s] the final simulation time. 
Periodic boundary conditions are chosen for simplicity. 
However, the proposed VQA framework can incorporate arbitrary boundary conditions by appropriately modifying the discrete derivative matrices and the right-hand side. 
This introduces additional cost function contributions into the optimization problem, as described in detail by \citeauthor{Over2024a}~\cite{Over2024a}. 

\Cref{eq:Burgers_PDE} is numerically solved in space and time. 
To this end, the space is discretized by $N_{\text{p}}$ equidistant points as $\hat{x}_j\,:\,j=0,\dots,N_{\text{p}}-1$ and $N_{\text{t}}$ points in time as $t^n\,:\,n=0,\dots,N_{\text{t}}-1$ with step sizes $\Delta \hat{x}$ and $\Delta t$, respectively. 
The time derivative is approximated by a first-order accurate implicit Euler method and the convective velocity is linearized w.r.t. the previous temporal solution. 

Central finite differences for the convective term do not preserve diagonal dominance of the discrete operator when the local P\'eclet number $\text{Pe}_{\Delta\hat x}=|u|\,\Delta\hat x/\nu$ exceeds two~\cite{Ferziger2020}. 
As a consequence, the solution develops spurious oscillations. 
For convection-dominated regimes, upwind-biased discretizations avoid this undesired effect by accounting for the local flow direction, at the price of introducing numerical diffusion. 
The behavior of central, first-order, and higher-order upwind-biased schemes across different P\'eclet regimes has been studied for the advection--diffusion equation in Ref.~\cite{Bengoechea2025}. 
Here, a first-order upwind scheme is employed, in which the convective derivative is approximated by either a backward or forward difference. 
The corresponding scheme is selected depending on the sign of the local velocity, using the classical \texttt{min/max} operation. 
Together with the semi-implicit treatment of the nonlinear convective term, the discrete form of the Burgers' equation reads 
\begin{equation}
\begin{aligned}
     \frac{u_j^{n+1} - u_j^{n}}{\Delta t} & + \underbrace{\max[u_j^n,0]}_{m^+_j \, u_j^{n}} \, \frac{u_{j}^{n+1} - u_{j-1}^{n+1}}{\Delta \hat{x}}  \\
                                         & + \underbrace{\min[u_j^n,0]}_{m^-_j \, u_j^{n}} \, \frac{u_{j+1}^{n+1} - u_{j}^{n+1}}{\Delta \hat{x}} \\
                                         &\qquad \qquad = \nu \, \frac{u_{j+1}^{n+1}-2u_j^{n+1}+u_{j-1}^{n+1}}{\Delta \hat{x}^2} \,,
\end{aligned}
\label{eq:Burgers_discrete}
\end{equation}
The mask functions $m^{\pm}_j \in \{0,1\}$ replace the \texttt{min/max} operations and are determined by the sign of the known velocity $u^n_j$ at $t^n$, i.e., 
\begin{equation}
    m^+_j = \begin{cases} 1 & \text{if } u^n_j \geq 0 \,, \\ 0 & \text{otherwise} \,, \end{cases}
    \qquad 
    m^-_j = 1 - m^+_j \,.
    \label{eq:mask_functions}
\end{equation}
Hence, $m^+$ marks the grid points $j$ with positive flow direction and $m^-$ those with negative flow direction. 
Since the functions $m^{\pm}$ depend on $u^n$, they are time-dependent and have to be updated after each time step~\cite{Bengoechea2025}. 

By rearranging \cref{eq:Burgers_discrete}, the resulting LSE reads
\begin{equation}
\begin{aligned}
    \Bigg( & \underbrace{I - \frac{\nu\,\Delta t}{\Delta \hat{x}^2} \, D_2}_{L}
        + \underbrace{\frac{\Delta t}{\Delta \hat{x}} \operatorname{diag}(m^{+}) \operatorname{diag}(u^{n})\, D_{\text{B}}}_{C^+(u^n)} \\
         & + \underbrace{\frac{\Delta t}{\Delta \hat{x}} \operatorname{diag}(m^{-}) \operatorname{diag}(u^{n})\, D_{\text{F}}}_{C^-(u^n)} \Bigg)\, u^{n+1} = u^n \,,
        \end{aligned}
    \label{eq:LSE_Burgers}
\end{equation}
where $I \in \mathbb{R}^{N_\text{p} \times N_\text{p}}$ denotes the identity matrix, and $D_2$, $D_\text{B}$, and $D_\text{F} \in \mathbb{R}^{N_\text{p} \times N_\text{p}}$ refer to the central second-order, backward first-order, and forward first-order difference stencils, respectively. 
While the diffusive operator $L$ is constant in time, the convective operators $C^\pm$ depend on the previous solution through the velocity $u^n$ and the mask functions $m^\pm$. 
There, $\operatorname{diag}(\cdot)$ denotes a diagonal matrix whose entries are defined by the argument. 
For brevity, we write \cref{eq:LSE_Burgers} as $(L + C^+ + C^-)\,u = f$ in the following, with the unknown $u = u^{n+1}$ and the right-hand side $f = u^n$, suppress the dependence of $C^\pm$ on $u^n$, and use the superscript $\pm$ to refer to both variants simultaneously. 

Analogous to \cref{sec:Panel_method}, the cost function is defined as the squared norm of the residual $r = (L + C^+ + C^-)\,u - f$. 
Assuming real-valued quantities, the expansion of the cost function contains ten contributions, i.e., 
\begin{equation}
\begin{aligned}
    J(u) := & \| (L + C^+ + C^-) \, u - f \|^2_2   \\
           = & u^\text{T} \, (L + C^+ + C^-)^\text{T}(L + C^+ + C^-) \, u   \\ 
            &\quad -2 \, f^\text{T} \, (L+C^++C^-) \, u + f^\text{T} \, f  \\ 
           = & u^\text{T}L^\text{T}Lu + u^\text{T}{C^+}^\text{T}{C^+}u + u^\text{T}{C^-}^\text{T}C^-u   \\ 
    +2 &u^\text{T}L^\text{T}C^+u + 2u^\text{T}L^\text{T}C^-u + 2u^\text{T}{C^+}^\text{T}{C^-}u   \\ 
    -2 &f^\text{T}Lu - 2f^\text{T}{C^+}u - 2f^\text{T}{C^-}u + f^\text{T}f\,. 
    \end{aligned}
    \label{eq:Burgers_J}
\end{equation}
The cross term $2\,u^\text{T}{C^+}^\text{T}C^-u$ vanishes, as the element-wise product of the mask functions cancels, i.e., $\operatorname{diag}(m^+)\operatorname{diag}(m^-) = 0$. 
Of the remaining contributions, the constant offset $f^\text{T}f$ is not evaluated on the QC, cf.\ \cref{sec:Panel_method}. 
With the ansatz of \cref{fig:ansatz}, the solution $u = \lambda_0 \, \ket{\xi(\lambda_\text{c})}$ is formed by the scaling factor $\lambda_0$ and the normalized state $\ket{\xi(\lambda_\text{c})}$, parameterized by $\lambda_\text{c} \in \mathbb{R}^{N_\text{c}}$. 
At each time step, the resulting optimization problem of \cref{eq:Burgers_J} reads $\min_{\lambda} J\big(u(\lambda)\big)$. 

To realize the quantum gates of the non-unitary matrices $L$, $D_\text{B}$, and $D_\text{F}$, these could be decomposed into linear combinations of single nonzero diagonals, as proposed by \citeauthor{Bengoechea2025}~\cite{Bengoechea2025}. 
Instead, block encoding~\cite{Bengoechea2026} and operator learning~\cite{Over2026} are combined to implement these operators, which leads to more compact quantum circuits, with the achievable compression depending on the underlying hardware~\cite{Wei2023}. 

\begin{figure*}[htbp]
    \centering
    \raisebox{-145.443pt}{\includegraphics{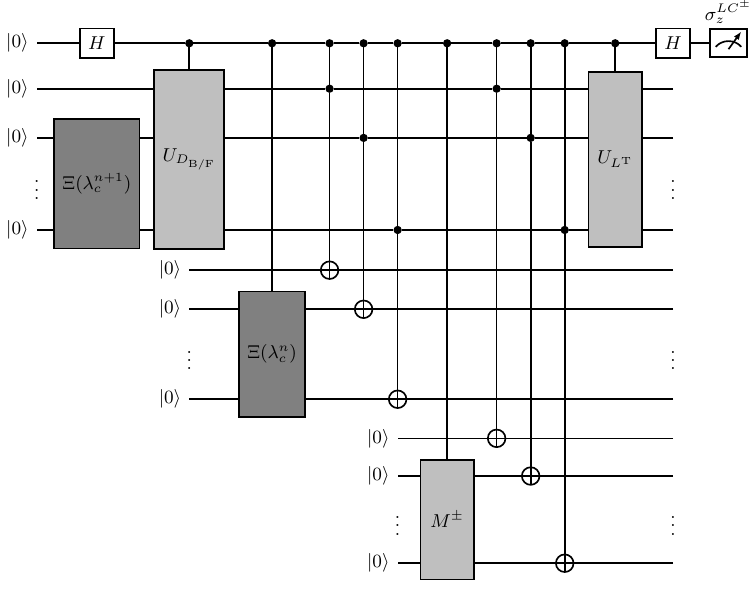}}
    \caption{
    Hadamard-test circuit for the expectation values $\sigma^{LC^\pm}_z$, corresponding to the terms $u^\text{T}L^\text{T}C^\pm u$ in \cref{eq:Burgers_J}. 
    The two secondary registers, each extended by a block-encoding ancilla, are prepared by $\Xi(\lambda_\text{c}^n)$ and $M^\pm$. 
    The CNOT ladders realize the pointwise (Hadamard) products with $\ket{\xi^n}$ and $\ket{\mu^\pm}$. 
    The circuit for $C^-$ follows by replacing $M^+$ and $U_{D_\text{B}}$ with $M^-$ and $U_{D_\text{F}}$.}
    \label{fig:Circuits_AB}
\end{figure*}

In the following, the Hadamard-test circuits to evaluate the terms in the cost function of \cref{eq:Burgers_J} are described, where the constant factors $\nu$, $\Delta t$, and $\Delta \hat{x}$ in $L$ and $C^\pm$ are omitted for clarity. 
For the quadratic term $u^\text{T}L^\text{T}L\,u$, the block encoding $U_{LL}$ of $L^\text{T}L$ according to \cref{eq:block_encoding} is inserted into the circuit of \cref{fig:PanelCircuit_Square}. 
The expectation value $\sigma_z^{LL} = \bra{\xi} L^\text{T} L/\alpha_{LL} \ket{\xi}$ is measured such that $u^\text{T}L^\text{T}L\,u = (\lambda_0^{n+1})^2\, \alpha_{LL}\, \sigma_z^{LL}$. 
Here, the factors $\lambda_0^{n+1}$ and $\alpha_{LL}$ are associated with the state preparation and the block encoding, respectively. 
As in \cref{sec:Panel_method}, the remaining subblocks of the block encoding vanish in the measured expectation value, since the block-encoding ancilla is initialized in $\ket{0}$. 
The mixed terms $u^\text{T}L^\text{T}C^\pm u = u^\text{T}L^\text{T} \operatorname{diag}(m^\pm) \operatorname{diag}(u^n)\, D_\text{B/F}\, u$ are evaluated with the same circuit structure shown in \cref{fig:Circuits_AB}. 
The measured expectation values $\sigma^{LC^\pm}_z$ are rescaled to recover the cost function contributions $u^\text{T} L^\text{T} C^\pm u = (\lambda_0^{n+1})^2 \lambda_0^{n} \, \lambda_0^{\pm} \alpha_L \alpha_{D_\text{B/F}} \sigma^{LC^\pm}_z$. 
The normalization factors $\lambda_0^{n+1}$, $\lambda_0^{n}$, and $\lambda_0^{\pm} = \|m^\pm\|_2$ correspond to the state preparation of $u$, $u^n$, and $m^\pm$, respectively, while the subnormalization factors $\alpha_L$ and $\alpha_{D_\text{B/F}}$ come from the block encodings. 

To measure the expectation values $\sigma^{LC^\pm}_z = \bra{\xi} L^\text{T} \operatorname{diag}(\ket{\mu^\pm}) \operatorname{diag}(\ket{\xi^n}) \, D_\text{B/F}\ket{\xi}/(\alpha_L \alpha_{D_\text{B/F}})$ on the Hadamard-test ancilla, additional quantum registers must be prepared with previously computed states~\cite{Lubasch2020}. 
These are coupled through CNOT ladders to perform the pointwise (Hadamard) products~\cite{Holmes2023}. 
This operation is indicated here by the diagonal operators. 
The register for $\ket{\xi^n}$ is prepared using the same ansatz $\Xi$ of \cref{fig:ansatz}, as illustrated in \cref{fig:Circuits_AB}, which allows the parameters $\lambda_\text{c}^n$ obtained at the preceding time step to be reused. 
The states $\ket{\mu^\pm}$ encoding the mask functions $m^\pm$ are prepared by $\ket{\mu^\pm}=\,M^\pm \ket{0}$, such that $m^\pm = \lambda_0^\pm \ket{\mu^\pm}$. 
The ansätze $M^\pm$ are determined at each time step $t^n$ from the local flow direction. 

Each secondary register used for the pointwise multiplication requires its own ancilla qubit initialized in $\ket{0}$ to suppress unwanted contributions arising from the multiplication of block-encoded operators. 
To illustrate this, consider the product of the block encodings $U_{L^\text{T}}$ and $U_{D_\text{B}}$ acting on a shared ancilla, 
\begin{equation}
    \begin{bmatrix} L^\text{T}/\alpha_L & \ast  \\ \ast & \ast  \\ \end{bmatrix} \begin{bmatrix} D_\text{B}/\alpha_{D_\text{B}} & \ast  \\ \ast & \ast  \\ \end{bmatrix}\!=\!\begin{bmatrix} L^\text{T} D_\text{B}/(\alpha_L \alpha_{D_\text{B}}) {+} \hat{*} & \ast  \\ \ast & \ast  \\ \end{bmatrix}. 
    \label{eq:BE_product}
\end{equation}

The undesired contribution ($\hat{\ast}$) in the upper-left block of \cref{eq:BE_product} originates from the off-diagonal blocks of the individual block encodings. 
To eliminate $\hat{\ast}$ while incorporating the pointwise multiplication with $\ket{\xi^n}$, the additional register is extended by one ancilla initialized as $\ket{0} \otimes \ket{\xi^n}$, see \cref{fig:Circuits_AB}. 
In the block structure of the block-encoding ancilla, the pointwise product then acts as $\ket{0}\bra{0} \otimes \operatorname{diag}(\ket{\xi^n})$, which removes the coupling between the off-diagonal blocks, 
\begin{equation}
\begin{aligned}
    \begin{bmatrix} L^\text{T}/\alpha_L & \ast  \\ \ast & \ast  \\ \end{bmatrix} \begin{bmatrix} \operatorname{diag}(\ket{\xi^n}) & 0 \\ 0 & 0  \\ \end{bmatrix} \begin{bmatrix} D_\text{B}/\alpha_{D_\text{B}} & \ast \\ \ast & \ast  \\ \end{bmatrix} = \\ 
    \begin{bmatrix} L^\text{T} \operatorname{diag}(\ket{\xi^n}) D_\text{B}/(\alpha_L \alpha_{D_\text{B}}) & \ast  \\ \ast & \ast  \\ \end{bmatrix}\,.
    \end{aligned}
    \label{eq:BE_pointwise}
\end{equation}
The pointwise multiplication with $\ket{\mu^\pm}$ is treated analogously. 
The remaining blocks ($\ast$) in \cref{eq:BE_pointwise} do not contribute to the expectation value measured in the Hadamard test, due to the $\ket{0}$ initialization of the block-encoding ancilla, cf.~\cref{sec:Panel_method}. 

\begin{figure*}[htbp]
    \centering
    \raisebox{-188.46011pt}{\includegraphics{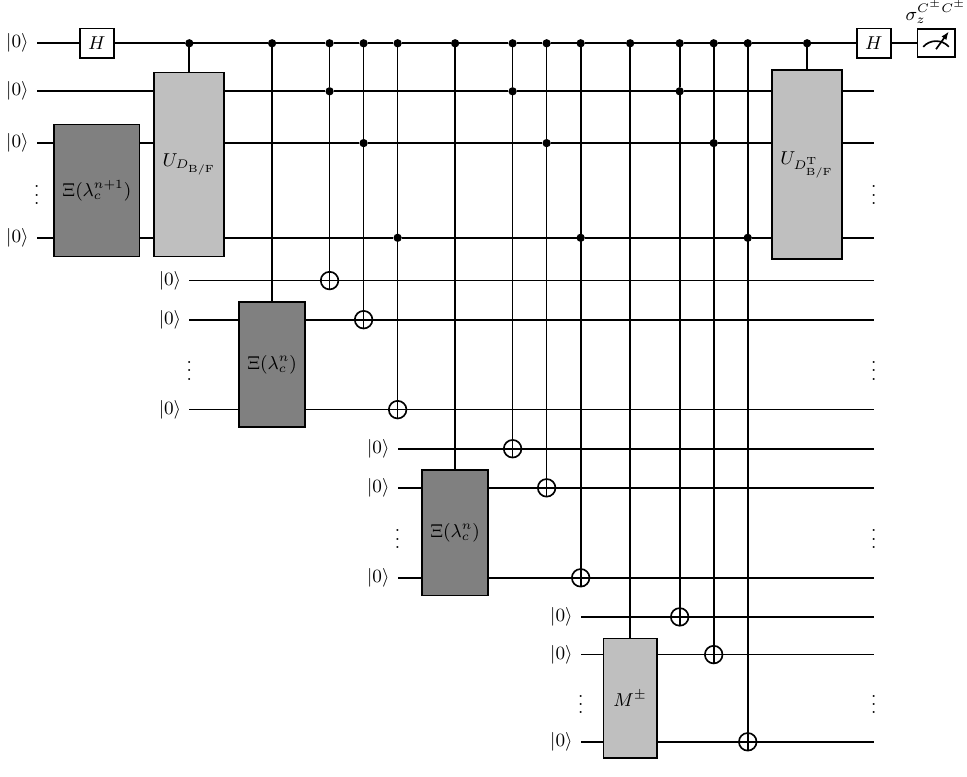}}
    \caption{
    Hadamard-test circuit for the expectation values $\sigma^{C^\pm C^\pm}_z$, corresponding to the terms $u^\text{T}{C^\pm}^\text{T}C^\pm u$ in \cref{eq:Burgers_J}. 
    The register structure and pointwise products are analogous to \cref{fig:Circuits_AB}.}
    \label{fig:Circuits_BB}
\end{figure*}

For the quadratic terms, the simplification $\operatorname{diag}(m^\pm)^2 \! = \! \operatorname{diag}(m^\pm)$ of the mask functions delivers 
\begin{equation}
\begin{aligned}
   & u^\text{T}{C^\pm}^\text{T}C^\pm u = \\
   & u^\text{T} D_\text{B/F}^\text{T} \operatorname{diag}(u^n) \operatorname{diag}(m^\pm) \operatorname{diag}(u^n)\, D_\text{B/F}\, u \,,
\end{aligned}
\end{equation}
so that only one quantum register for the mask states $\ket{\mu^\pm}$ is required. 
Both terms are evaluated with the Hadamard-test circuit shown in \cref{fig:Circuits_BB}, substituting $M^+$ by $M^-$ and $U_{D_\text{B}}$ by $U_{D_\text{F}}$ in the corresponding gates. 
As for the mixed terms, the secondary registers implementing the pointwise multiplications are extended by one ancilla per diagonal matrix. 
The circuit computes the expectation values 
\begin{equation}
\begin{aligned}
    & \sigma_z^{C^\pm C^\pm} = \\ & \bra{\xi} D_\text{B/F}^\text{T} \operatorname{diag}(\ket{\xi^n}) \operatorname{diag}(\ket{\mu^{\pm}}) \operatorname{diag}(\ket{\xi^n})\, D_\text{B/F} \ket{\xi} / \alpha_{D_\text{B/F}}^2 \,,
    \end{aligned}
\end{equation}
which are rescaled to recover the cost-function contributions $u^\text{T} {C^\pm}^\text{T} C^\pm u = (\lambda_0^{n+1}\, \lambda_0^{n}\, \alpha_{D_\text{B/F}})^2\, \lambda_0^{\pm}\, \sigma^{C^\pm C^\pm}_z$. 
The scaling factors $\lambda_0^{n+1}$, $\lambda_0^{n}$, and $\lambda_0^{\pm}$ are associated with the state preparation, while $\alpha_{D_\text{B}}$ and $\alpha_{D_\text{F}}$ are the subnormalization factors of block encoding the backward $D_\text{B}$ and forward $D_\text{F}$ derivative matrices, respectively. 

\begin{figure*}[htbp]
    \centering
    \raisebox{-145.56062pt}{\includegraphics{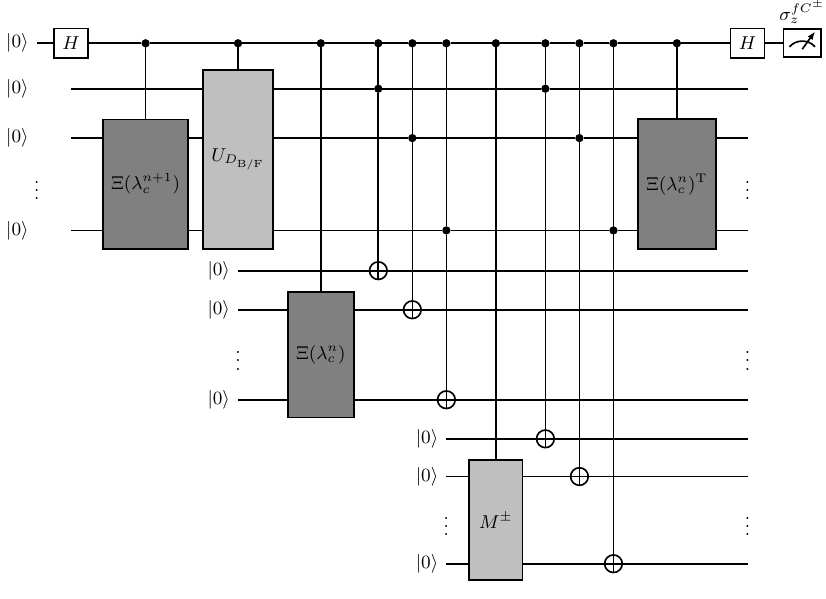}}
    \caption{Hadamard-test circuit for the expectation values $\sigma^{fC^\pm}_z$, corresponding to the terms $f^\text{T}C^\pm u$ in \cref{eq:Burgers_J}. 
    Since $f=u^n$ is prepared by $\Xi(\lambda_\text{c}^n)$, the right-hand side is not block encoded.}
    \label{fig:Circuits_fB}
\end{figure*}

The linear term $f^\text{T}Lu$ is evaluated with the circuit already introduced in \cref{fig:PanelCircuit_Overlap}. 
The resulting expectation value $\sigma_z^{fL} = \bra{\xi^n}L/\alpha_L\ket{\xi}$ is applied to recover $f^\text{T}Lu = \alpha_L \lambda_0^{n+1} \lambda_0^{n} \, \sigma_z^{fL}$. 
The terms $f^\text{T}C^\pm u$ are evaluated with the circuit shown in \cref{fig:Circuits_fB}, where again $m^+$ and $U_{D_\text{B}}$ are replaced by $m^-$ and $U_{D_\text{F}}$. 
As in the previous cases, two additional registers are employed to perform the pointwise multiplications. 
In contrast to the evaluation of the quadratic terms, no additional ancilla qubit is required for encoding the right-hand side, since the ansatz $\Xi(\lambda_\text{c}^n)$ prepares $f = u^n = \lambda^n_0 \Xi(\lambda_\text{c}^n) \ket{0}$. 
Furthermore, only one block encoding for the operators $D_\text{B/F}$ is needed. 
The expectation values $\sigma_z^{fC^\pm} = \bra{\xi^n} \operatorname{diag}(\ket{\mu^\pm}) \operatorname{diag}(\ket{\xi^n}) D_\text{B/F}/\alpha_{D_\text{B/F}}\ket{\xi}$
are used to calculate $f^\text{T}C^\pm u = \alpha_{D_\text{B/F}} \lambda_0^{n+1} (\lambda_0^n)^2 \lambda_0^\pm \, \sigma_z^{fC^\pm}$. 

\begin{figure}[htbp]
    \centering
    \raisebox{-53.15524pt}{\includegraphics{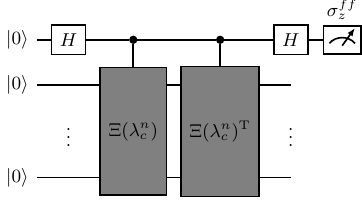}}
    \caption{Hadamard-test circuit for the expectation value $\sigma^{ff}_z$, corresponding to the term $f^\text{T}f$ in \cref{eq:Burgers_J}. 
    Since $f^\text{T}f=(\lambda_0^n)^2$ is known classically, this circuit is shown only for completeness.}
    \label{fig:Circuits_ff}
\end{figure}

The final term in the cost function is $f^\text{T}f$ with $f = u^n= \lambda_{0}^n \, \Xi(\lambda_\text{c}^n) \ket{0}$. 
This could in principle be evaluated with the circuit of \cref{fig:Circuits_ff}. 
However, the overlap of a state with itself is equivalent to $f^\text{T}f = (\lambda_{0}^n)^2 \braket{\xi^n|\xi^n}= (\lambda_{0}^n)^2$. 
Therefore, no quantum circuit evaluation is needed for this contribution to $J$. 
As this term is constant w.r.t. the optimization parameters, it does not affect the minimizer and it is only required to evaluate the absolute value of $J$. 

\subsection{Update of Mask Functions}
It remains to specify how the mask functions $m^\pm$ are obtained. 
In classical implementations, these functions are updated at each time step by applying the \texttt{min/max} operations to the velocity field \cite{Ferziger2020}. 
However, within a VQA only the optimized parameters $\lambda^{n+1}$ are known, and these do not directly provide the individual amplitudes of the state.
Therefore, updating $m^\pm$ first requires reconstructing $u^{n+1}$ from the ansatz $\Xi(\lambda_\text{c}^{n+1})$ through quantum state tomography. 
This extraction of the velocity information implies an exponential scaling with the number of qubits as $\mathcal{O}(2^{n_\text{s}})$ and negates any potential quantum advantage. 
This classical bottleneck is highlighted in red in \cref{alg:classical_minmax}. 
In addition, line~\ref{line:prepare+-} shows that the updated mask functions $m^\pm$ must subsequently be prepared as quantum states $\ket{\mu^\pm}$ before the circuits in \cref{fig:Circuits_AB,fig:Circuits_BB,fig:Circuits_fB} can be assembled for the next time step. 

We propose an alternative in which the mask functions $m^{\pm}$ are updated only at the zero-crossings of the velocity $u^{n+1}$. 
This approach can be interpreted as front tracking of the zero-crossings. 
It requires the Courant--Friedrichs--Lewy (CFL) condition $\mathrm{CFL} = \|u\|_\infty \, \Delta t / \Delta\hat{x} \leq 1$ to be satisfied, so that each zero-crossing, i.e., each sign change in $u$, propagates by at most one $\Delta\hat{x}$ per time step. 
Note that this condition is imposed by the tracking strategy, not by numerical stability of the method. 
Therefore, it must also apply for implicit time schemes. 
Consequently, instead of extracting the full solution from the quantum register, it suffices to determine the sign of $u^{n+1}$ at the zero-crossings identified at the previous time step $t^n$ and at their neighboring grid points. 
To this end, the state $\Xi(\lambda_\text{c}^{n+1})\ket{0}$ is measured just at those points. 
The mask functions are then updated locally at these locations by combining the selective measurement outcomes with the mask from the previous time step. 
The subsequent state preparation of the updated mask functions is particularly efficient because $m^\pm$ consists of $N_\text{d}\,n_\text{mzc}/2$ contiguous intervals, where $n_\text{mzc}$ is the maximum number of zero-crossings per dimension and $N_\text{d}$ the spatial dimensions. 
A uniform superposition of basis states $e_j$ forming one of the intervals, can be prepared exactly with $\mathcal{O}(n_\text{s})$ gates~\cite{Shukla2024,Shukla2026}. 
Combining all the intervals requires $\mathcal{O}(\log (N_\text{d}\,n_\text{mzc}))$ ancillas and leads to a total of $\mathcal{O}((N_\text{d}\,n_\text{mzc}) \, n_\text{s}\log (N_\text{d}\,n_\text{mzc}))$ gates, which is linear in $n_\text{s}$.
In terms of circuit evaluations, this strategy reduces the overhead exponentially compared to full state tomography at each time step, which is required by the classical \texttt{min/max} operation used in the upwind-biased convective schemes of Ref.~\cite{Bengoechea2025}.

\begin{algorithm}[H]
\caption{Hybrid time-stepping scheme for the upwind VQA. The classical bottleneck of reconstructing $u^{n+1}$ to update $m^\pm$ with \texttt{min/max} is highlighted in red.}
\label{alg:classical_minmax}
\begin{algorithmic}[1]

    \Require $(\lambda_0, \, \lambda_\text{c})^0 \rightarrow u^0=\lambda_0^0 \, \Xi(\lambda_\text{c}^0) \ket{0}$
    \algcomment{State preparation}
    \Require $m^{+}$, $m^{-}$

    \For {$ 0 \leq n \leq N_\text{t}-1$}
    \algcomment{Time loop}
    
        \State \label{line:prepare+-} $\text{Prepare $m^{\pm}$} \rightarrow \ket{\mu^\pm} = M^\pm \ket{0}$
        \algcomment{Class./Qua.}

        \While{\text{not converged and} $k$ < \texttt{maxit}}
        \algcomment{Opti. Loop}
            \State $\text{VQA solution} \rightarrow (\lambda_0, \, \lambda_\text{c})^{n+1}$
            \algcomment{Class./Qua.}
        \EndWhile

        \State ${\color{red}\text{Evaluate ansatz } u^{n+1} \gets \Xi(\lambda_\text{c}^{n+1})}$
        \algcomment{Tomography}

        \State ${\color{red} m^+, m^- \gets \texttt{min/max } u^{n+1}}$
        \algcomment{Classic}

        \State $(\lambda_0, \, \lambda_\text{c})^{n} \gets (\lambda_0, \, \lambda_\text{c})^{n+1}$
        \algcomment{Classic}

    \EndFor
\end{algorithmic}
\end{algorithm}

\begin{figure}[htbp]
    \centering
    \includegraphics{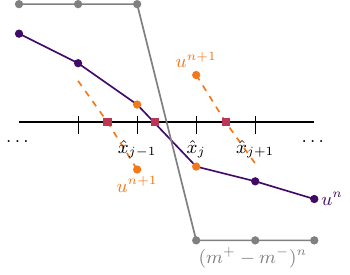}
    \caption{
    One-dimensional sketch of the evolution of one zero-crossing ($\square$) from $t^n$ (solid line) to $t^{n+1}$ (dashed lines, two possible outcomes). 
    Under the CFL condition, it moves by at most one grid point. 
    For clarity, the mask functions $m^{\pm} \in \{0,1\}$ are combined into the single function $(m^{+}-m^{-})^n \in \{-1,1\}$ (gray solid line).}
    \label{fig:Zerocross}
\end{figure}

\begin{figure}[htbp]
    \centering
    \raisebox{-53.41943pt}{\includegraphics{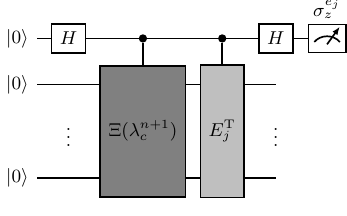}}
    \caption{Hadamard-test circuit for the expectation value $\sigma^{e_j}_z=\bra{0} E_j^\text{T}\, \Xi(\lambda_\text{c}^{n+1}) \ket{0}$, which equals the amplitude $\xi^{n+1}_j = u^{n+1}_j/\lambda_0^{n+1}$ at $\hat{x}_j$. The preparation of the product state $e_j=\ket{\text{bin}(j)}$ consists of $X$ gates only in $E_j$.}
    \label{fig:Circuits_selectCross}
\end{figure}

To selectively measure the quantum register, the basis states $e_j = \ket{\text{bin}(j)}$ introduced in \cref{sec:Quantum_Model} are used, each of which corresponding to a single spatial point $\hat{x}_j$. 
Since these are product states, the state preparation is efficiently performed by an ansatz $E_j$ consisting only of $X$ gates. 
Overlapping $e_j$ with the state $\Xi(\lambda_\text{c}^{n+1})\ket{0}$ in the Hadamard test of \cref{fig:Circuits_selectCross} acts as a spatial selector that returns the expectation value $\sigma^{e_j}_z=\bra{0} E^\text{T}_j \Xi(\lambda_\text{c}^{n+1}) \ket{0}$ equal to the real-valued amplitude $\xi^{n+1}_j$ of $\ket{\xi^{n+1}}$ at the point $\hat{x}_j$. 
This is used to obtain the signs of $u_{j^n}^{n+1}$ and $u_{{(j-1)}^{n}}^{n+1}$ at the zero-crossing location $j^n$ and the adjacent point ${(j-1)}^{n}$ for the previous time step $t^n$, whose position is known from the mask function $m^{\pm}$, cf.~\cref{fig:Zerocross}. 
The corresponding sign comparison is performed in line~\ref{line:if_cross} of \cref{alg:front_tracking}, where the modifications w.r.t. \cref{alg:classical_minmax} are highlighted in red. 

\Cref{fig:Zerocross} illustrates the comparison procedure with the solution at $t^n$ (solid line), possible solutions at $t^{n+1}$ (dashed lines), and the zero-crossings (squares). 
Here, $j^n$ denotes the first grid point to the right of the zero-crossing at $t^n$, such that $u^n_{(j-1)^n}$ and $u^n_{j^n}$ have opposite signs, as encoded in the mask functions $m^\pm$. 
The front displacement is determined by measuring the sign of $u^{n+1}$ at the previous zero-crossing location $j^n$ and comparing it with the sign of $u^n$ in $m^{\pm}$ at $t^n$. 
The update rule is as follows. 
If the sign at position $j^n$ has changed, the zero-crossing has moved one grid point to the right. 
Otherwise, the sign of $u^{n+1}$ at the neighboring point $(j-1)^n$ is measured and a sign change indicates a front displacement by one grid point to the left. 
In each case, the mask functions and the zero-crossing position are updated accordingly. 
If neither sign has changed, the zero-crossing remains at its original position. 
This procedure is repeated for each zero-crossing present in the solution with at most two Hadamard tests per zero-crossing. 
\Cref{alg:if_question} summarizes the conditional logic for tracking a single zero-crossing from $t^n$ to $t^{n+1}$. 

\begin{algorithm}[H]
\caption{Hybrid classical-quantum upwind with zero-cross (front) tracking, where modifications w.r.t. \cref{alg:classical_minmax} are highlighted in red.}
\label{alg:front_tracking}
\begin{algorithmic}[1]

    \Require $(\lambda_0, \, \lambda_\text{c})^0 \rightarrow u^0 = \lambda^0_0 \, \Xi(\lambda_\text{c}^0)\ket{0}$
    \algcomment{State preparation}
    \Require $m^+, \, m^-$, $x_j$ zero-cross
    \algcomment{One zero-crossing}

    \For {$ 0 \leq n \leq N_\text{t}-1$}
    \algcomment{Time loop}
    
        \State $\text{Prepare $m^\pm$} \rightarrow \ket{\mu^\pm} = M^\pm \ket{0}$
        \algcomment{Class./Qua.}

        \While{\text{not converged and} $k$ < \texttt{maxit}}
        \algcomment{Opti. loop}
            \State $\text{VQA solution} \rightarrow (\lambda_0, \, \lambda_\text{c})^{n+1}$
            \algcomment{Class./Qua.}
        \EndWhile

        \State ${\color{red}\text{Measure } u_{{(j{-}1)}^n}^{n+1}, u_{j^n}^{n+1} \gets \bra{0} E_j^{\text{T}} \,\Xi({\lambda}_\text{c}^{n+1})\ket{0}}$
        \algcomment{Cl./Q.}

        \State \label{line:if_cross} ${\color{red}\text{if sgn$(u_{{(j{-}1)}^n}^{n+1}, u_{j^n}^{n+1})  \neq (m_{j-1}^{+/-},m_j^{+/-})^n$}}$
        \algcomment{Class.}

            \State ${\color{red} \qquad \text{Update } m_j^{+/-}, m_{j-1}^{+/-}, x_j}$
            \algcomment{Classic}

        \State $(\lambda_0,\, \lambda_\text{c})^n \gets (\lambda_0, \, \lambda_\text{c})^{n+1}$
        \algcomment{Classic}
    \EndFor
\end{algorithmic}
\end{algorithm}

\begin{algorithm}[H]
\caption{Conditional update for tracking a single zero-crossing from $t^n$ to $t^{n+1}$.}
\label{alg:if_question}
\begin{algorithmic}[1]
    \Require $u^{n+1}_{j^n}$, $u^{n+1}_{(j-1)^{n}}$, and $m^{+}$
    \If{$\text{sign } u^{n+1}_{j^n} \neq \text{sign } m^+$}
        \State zero-crossing moved one $\Delta x$ to the right
    \ElsIf{$\text{sign } u^{n+1}_{j^n} = \text{sign } m^+$}
        \If{$\text{sign } u^{n+1}_{(j-1)^{n}} \neq \text{sign } m^+$}
            \State zero-crossing moved one $\Delta x$ to the left
        \Else 
            \State zero-crossing in the same position
        \EndIf
    \EndIf
\end{algorithmic}
\end{algorithm}

The proposed quantum upwind technique tracks the zero-crossings over time by comparing the signs of the new computed solution with the sign information of the previous time step. 
To this end, it requires the locations of all fronts to be known initially, which is the case at $t^0$, where $u_0$ is defined classically. 
However, the method fails to detect zero-crossings that newly emerge, e.g., when a source term perturbs the flow at arbitrary locations and times. 
In such cases, \cref{alg:classical_minmax} can be applied until the new fronts are detected, after which the more efficient \cref{alg:front_tracking} is resumed. 

A further limitation concerns the number of measurement shots required to resolve the sign at a zero-crossing. 
For amplitude encoding, an increase of spatial resolution implies the amplitude $\xi_j = u_j/\lambda_0$ to decrease as $\mathcal{O}(2^{-n_\text{s}/2})$, and resolving the sign then requires $\mathcal{O}(2^{n_\text{s}})$ shots. 
In the vicinity of a zero-crossing, the amplitudes are further reduced, since $|u_j|$ itself approaches zero. 
However, a misidentified sign at a point where $|u_j| \approx 0$ has only a minor effect on the upwind scheme, since the corresponding convective flux is negligible. 
In particular, the sign error in $u_j$ can be bounded with the P\'eclet condition $\text{Pe}_{\Delta\hat{x}} < 2$ as $\texttt{err}_{|u|}<2 \, \nu/\Delta\hat{x}$. 
Meaning that an increase in resolution increases as well the threshold, i.e.,~$\texttt{err}_{|u|} \sim O(1/\Delta\hat{x})$. 
Therefore, it is sufficient to resolve the sign within the prescribed tolerance, which bounds the additional shot overhead near the zero-crossings.

An alternative quantum approach for extracting the directional information from $\Xi(\lambda^{n+1}_\text{c})$ is based on the decomposition of a unitary diagonal operator $D_\text{d}=\operatorname{diag}(d) \in \mathbb{R}^{n_\text{s} \times n_\text{s}}$ with $d \in \{1,-1\}$ into an ansatz $M_\text{d}(\tilde{\lambda}_\text{c})$ of uniformly controlled $R_z(\tilde{\lambda}_m)$ gates and a global phase $P_h(\tilde{\lambda}_0)$~\cite{Shende2006}. 
The velocity direction can be encoded in the parameters of $M_\text{d}(\tilde{\lambda}_\text{c})$ by maximizing the overlap with the solution state $\Xi(\lambda^{n+1}_\text{c})$ 
\begin{equation}
   \min_{\tilde{\lambda}_\text{c}} \; 1 - \bra{0} \Xi(\lambda_\text{c}^{n+1})^\text{T}\, M_\text{d}(\tilde{\lambda}_\text{c})\, H^{\otimes n_\text{s}}\ket{0} \, ,
\end{equation}
which can be evaluated with the Hadamard-test circuits of \cref{fig:Circuits_ff,fig:Circuits_selectCross}. 
Note that, the $H$ gates are included to consider all entries of $D_\text{d}$. 
Since the overlap is proportional to $\sum_j d_j\, \xi^{n+1}_j$, it is maximized by $d_j = \operatorname{sgn}(\xi^{n+1}_j)$, so that the flow direction can be read off from the optimized parameters $\tilde\lambda_\text{c}$. 
However, $M_\text{d}$ requires a number of parameters $\tilde\lambda_\text{c}$ that scales exponentially $\mathcal{O}(2^{n_\text{s}})$ with the number of qubits. 
Hence, this approach is not pursued further. 

\subsection{Test Case and Numerical Setup}
To demonstrate the front-tracking strategy in combination with the upwind scheme, we solve variationally \cref{eq:Burgers_discrete} for a bidirectional flow with the initial condition
\begin{equation}
\begin{aligned}
    u_0(\hat{x}) = {} & 0.0285\, \exp\!\left(-\frac{(\hat{x} - 0.275)^2}{0.045}\right) \\
                      & - 0.006\, \exp\!\left(-\frac{(\hat{x} - 0.525)^2}{0.045}\right) ,
\end{aligned}
\label{eq:Burgers_IC}
\end{equation}
which contains both positive and negative velocities. 
Note that $u_0$ is not periodic, since $u_0(0) \approx 0.0053$ and $u_0(1) \approx -0.00004$. 
Therefore, the solution exhibits two zero-crossings, one at $\hat{x} \approx 0.54$~[m] and another at the periodic boundary $\hat{x}_{N_\text{p}-1}$. 
The spatial domain is discretized by $N_\text{p} = 16$ grid points with $\Delta \hat{x}=0.0625$~[m] and encoded in $n_\text{s} = 4$ qubits. 
$N_\text{t} = 10$ time steps are computed with a size $\Delta t = 2.08563$~[s]. 
With the kinematic viscosity $\nu = 2\cdot 10^{-4}$~[m$^2$/s], the maximum CFL number is $\text{CFL} = 0.95$. 
The maximum local P\'{e}clet number is $\text{Pe}_{\Delta\hat{x}} = 8.9$, which exceeds the threshold of $2$, above which central finite differences produce spurious oscillations~\cite{Ferziger2020}. 
Hence, the use of an upwind-biased schemes is necessary in this regime.

The ansatz $\Xi$ of \cref{fig:ansatz} has a depth of $d=5$, resulting in $N_\text{c} = 35$ parameters, and it is trained with the L-BFGS-B method of SciPy~\cite{Virtanen2020}, as in \cref{sec:Panel_method}. 
The gradients of the quadratic contributions to $J$ in \cref{eq:Burgers_J}, evaluated with the circuits of \cref{fig:PanelCircuit_Square,fig:Circuits_AB,fig:Circuits_BB}, are computed exactly using the parameter-shift rule~\cite{Schuld2019}. 
The gradients of the linear contributions to $J$, evaluated with the circuits of \cref{fig:PanelCircuit_Overlap,fig:Circuits_fB}, are approximated by second-order central finite differences with a step size of $h = 10^{-8}$. 
The optimization terminates when either the reduction of $J$ or its gradient reaches a tolerance of $\texttt{tol} = 10^{-15}$, or the maximum number of iterations exceeds $\texttt{maxiter} = 4000$. 

Although the solution is encoded in $n_\text{s} = 4$ qubits, the total number of qubits for the quadratic terms $u^\text{T} {C^\pm}^\text{T} C^\pm u$ in the circuit of \cref{fig:Circuits_BB} requires $21$ qubits. 
These correspond to the $n_\text{s}=4$ system qubits of the main register, one ancilla for the Hadamard test, one block-encoding ancilla, and three secondary registers of $n_\text{s}+1=5$ qubits each, two for the states $\ket{\xi^n}$ and one for the mask function $\ket{\mu^\pm}$. 
To reduce the cost of the state-vector simulation, the two registers for $\ket{\xi^n}$ are merged into a single register that encodes the classically computed pointwise square $(u_j^n)^2$. 
This simplification to a $16$ qubits circuit serves only to reduce the simulation cost. 
In a quantum implementation, classical access to $u^n$ is not available, and the multiplication is realized by the pointwise (Hadamard) product, cf. \cref{sec:Burgers}. 

In contrast to \cref{sec:Panel_method}, hierarchical learning is not employed in this case, as the lower hierarchy levels consistently converged to a local minimum, independent of the starting point and optimization settings. 
This is attributed to the highly non-convex landscape of $J$, to which the upwind discretization introduces additional competing contributions. 
Instead, a warm-start strategy proved more effective in our numerical experiments. 
For the first time step, all parameters $\lambda$ are initialized randomly from a continuous uniform distribution on $[0,4\pi)$. 
For subsequent time steps, the converged parameters at $t^n$ serve as the initial guess for the optimization at $t^{n+1}$. 
This is justified since, under the CFL condition, the solution changes only slightly between consecutive time steps. 
The initial parameterization $\lambda^0$ for $t^0$ is obtained by maximizing the overlap between the parameterized state $u^0 = \lambda^0_0 \Xi(\lambda_\text{c}^0)\ket{0}$ with the ansatz $\Xi$ of \cref{fig:ansatz} and the classical state $u^0$, which is accurately encoded using state preparation techniques reviewed in \cref{sec:Quantum_Model}. 

\subsection{Results}
\begin{figure}[htbp]
    \centering
    \captionsetup[subfigure]{position=top, justification=raggedright, singlelinecheck=false, skip=2pt}
    \begin{subfigure}[t]{\linewidth}
        \caption{}
        \raggedleft
        \label{fig:J_Burgers}
        \hspace*{-48.52731pt}\includegraphics{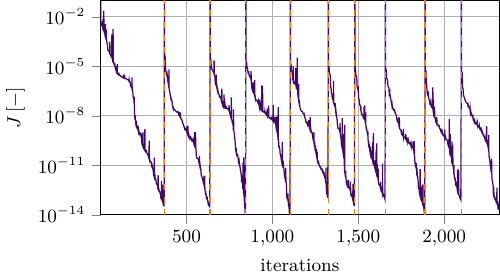}\hspace*{-0.2pt}
    \end{subfigure}

    \begin{subfigure}[t]{\linewidth}
        \caption{}
        \raggedleft
        \label{fig:time_solution_Burgers}
        \hspace*{-46.73575pt}\includegraphics{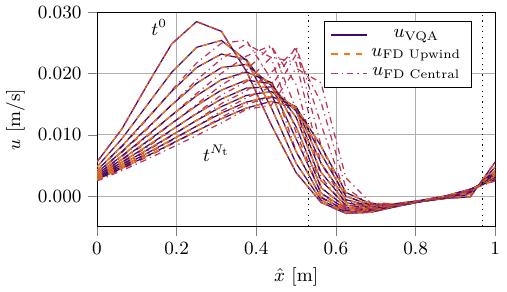}\hspace*{-5.31216pt}\hspace*{-0.1cm}
    \end{subfigure}

    \begin{subfigure}[t]{\linewidth}
        \caption{}
        \raggedleft
        \label{fig:front_Burgers}
        \hspace*{-34.91638pt}\includegraphics{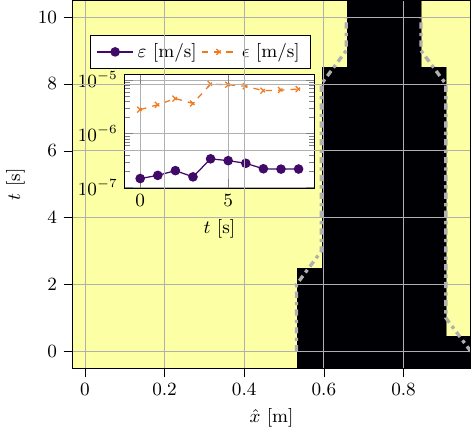}\hspace*{-0.2pt}\hspace*{-0.1cm}
    \end{subfigure}
    \caption{Results for Burgers' equation with $n_\text{s} = 4$. 
    (\subref{fig:J_Burgers}) Convergence of the cost function $J$. Vertical dashed lines mark the start of the optimization for each time step $t^n$. 
    (\subref{fig:time_solution_Burgers}) Velocity evolution from $t^0$ to $t^{N_\text{t}}$ obtained with VQA and classical finite-differences, where vertical dash-dotted lines mark the zero-crossings at $t^0$. 
    (\subref{fig:front_Burgers}) Space--time diagram of the flow direction, with light and dark regions indicating positive and negative velocities, respectively. 
    Vertical dotted lines mark the zero-crossings detected by the front-tracking strategy. 
    Inset: temporal evolution of the absolute $\varepsilon$ and relative $\epsilon$ errors w.r.t. the classical finite-difference solution solution based on LU decomposition.}
    \label{fig:Burgers_results}
\end{figure}

\Cref{fig:J_Burgers} shows the convergence of the optimization for each time step $t^n$, where the cost function $J$ decreases to approximately $10^{-14}$ in an average of $232$ iterations per time step. 
Such low value indicates a high accuracy, as shown in \cref{fig:time_solution_Burgers}, where the VQA and the classical finite-difference upwind solutions are visually indistinguishable. 
This can be confirmed in the inset of \cref{fig:front_Burgers} by the temporal evolution of the absolute $\varepsilon \sim 10^{-7}$ and the relative $\epsilon \sim 10^{-6}$ error. 
\Cref{fig:time_solution_Burgers} also shows heavy oscillations in the solution when the convective term of \cref{eq:Burgers_PDE} is approximated with a second-order central scheme. 
These large errors demonstrate the need for upwind-biased schemes in convection-dominated transport, here with $\text{Pe}_{\Delta\hat{x}} = 8.9>2$.
Regarding front detection over time, \cref{fig:front_Burgers} illustrates the propagation of the two zero-crossings in a space-time diagram with their detection (dashed lines). 

These results clearly demonstrate that the proposed method can accurately incorporate an upwind-biased scheme into the VQA framework without post-selection. 
Moreover, the front-tracking strategy requires a maximum of two selective measurements per zero-crossing, thereby avoiding full state tomography to extract the solution from the trained ansatz parameters at every time step. 

\section{Complexity}
\label{sec:Complexity}
The complexity of the proposed VQAs is evaluated in terms of gate and time, where the former characterizes the circuit resources and the latter quantifies the computational effort during the optimization. 
This analysis focuses only on the VQA optimization stage, leaving the complexity of the operator learning as a separate preprocessing step, which is discussed in detail in Ref.~\cite{Over2026}. 

The ansatz $\Xi(\lambda_\text{c})$ requires $\mathcal{O}(d\, n_\text{s})$ gates, i.e., it scales linearly with the number of qubits $n_\text{s}$~\cite{BravoPrieto2023,Bengoechea2026}. 
The gates $B$, $M^\pm$, and $E_j$ are assumed to efficiently prepare the states $\ket{\beta}$, $\ket{\mu^\pm}$, and $\ket{\text{bin}(j)}$ respectively, where $B$ uses the ansatz $\Xi(\lambda_\text{c})$ (cf. \cref{sec:Panel_method}). 
The selector state $\ket{\text{bin}(j)}$ is a product state, which is particularly efficient to prepare, requiring a maximum of $n_\text{s}$ Pauli-$X$ gates at circuit depth $\mathcal{O}(1)$. 

As mentioned above, the complexity of the operator learning is not analyzed here, as it constitutes an additional preprocessing optimization whose cost depends on the characteristics of the target operator, required error tolerance, and hardware constraints. 
In the resulting quantum representation of the discretized operator, each generic gate is modeled by a block of the unitary group $U(2^r)$ with constant block size $r$, which consumes gate resources of order $\mathcal{O}(4^{r-1})$ \cite{Over2026}. 

The total time complexity $\mathcal{T}$ per time step $t^n$ is decomposed into state preparation $\mathcal{T}_\text{p}$, cost function evaluation $\mathcal{T}_\text{c}$, derivative approximation $\mathcal{T}_\text{d}$, and optimization $\mathcal{T}_\text{o}$~\cite{Bengoechea2025}. 
Measurement complexity is neglected, as a noise-free state-vector simulation is considered here. In practice, however, the measurement effort depends on the Hadamard-test accuracy required to resolve the expectation values. 
State preparation scales with the total circuit depth as $\mathcal{T}_\text{p} = \mathcal{O}(d + d_\text{ol})$, where $d$ denotes the ansatz depth and $d_\text{ol}$ the depth of the learned circuit. 
The number of cost-function terms is determined by the number of operator decompositions $N_\text{o}$ in the least-squares formulations of \cref{eq:J_panel,eq:Burgers_J}, i.e., $N_\text{o} = 1$ for the panel method and $N_\text{o} = 3$ for the Burgers' equation.
The cost-function evaluation then scales as $\mathcal{T}_\text{c} = \mathcal{O}(N_\text{o}^2)$. 
For gradient-based optimization, derivative approximations with the parameter-shift rule or finite differences require additional circuit evaluations proportional to the number of variational parameters $N_\text{c} = \mathcal{O}(d\,n_\text{s})$, giving $\mathcal{T}_\text{d} = \mathcal{O}(N_\text{c})\,\mathcal{T}_\text{c} = \mathcal{O}(d\,n_\text{s}\,N_\text{o}^2)$. 
The optimization complexity $\mathcal{T}_\text{o}$ depends on the chosen method and the starting point. 
Combining all individual contributions, the total time complexity per time step is $\mathcal{T} = \mathcal{O}\!\big((d + d_\text{ol})\,N_\text{o}^2\,(1 + d\,n_\text{s}) \, \mathcal{T}_\text{o}\big)$, where $\mathcal{T}_\text{c} + \mathcal{T}_\text{d} = \mathcal{O}\big( N_\text{o}^2(1 + d\,n_\text{s})\big)$ denotes the total number of circuit evaluations per time step $t^n$.

For the upwind measurement, each zero-crossing requires at most two Hadamard test evaluations to determine whether the front has moved, one at $\hat{x}_j$ and another at the adjacent point $\hat{x}_{j-1}$. 
Crucially, this is not an iterative optimization but a single circuit evaluation, in which the state prepared by $\Xi(\lambda^{n+1}_\text{c})$ with the converged parameters is overlapped with the selector $e_j$. 
The number of circuit evaluations scales as $\mathcal{O}(N_\text{d}\,n_\text{zc})$, where $n_\text{zc}$ denotes the number of zero-crossings in one spatial dimension and $N_\text{d}$ the number of spatial dimensions. 
As mentioned, this replaces the reconstruction of all $2^{n_\text{s}}$ amplitudes by full state tomography, representing an exponential reduction in the number of required circuit evaluations, although the number of shots per evaluation increases with the spatial resolution. 

\section{Conclusion}
\label{sec:conclusions}
This work presents VQAs for linear and nonlinear CFD problems based on a Hadamard-test formulation of the least-squares residual. 
Operator learning provides compact circuits for arbitrary dense, non-unitary operators with a single block-encoding ancilla. 
In combination with the Hadamard test, the undesired subblocks of the block encodings do not contribute to the measured expectation values, so that neither post-selection nor mid-circuit measurements are required. 

The framework is validated on two representative CFD problems. 
First, the potential flow around a NACA~0012 airfoil is computed with the linear panel method. 
Second, the nonlinear Burgers’ equation is solved for a flow with time-varying local flow directions, using a first-order upwind scheme at a local P\'eclet number of $8.9$. 
In both cases, the VQA solutions show agreements of $10^{-4}\,\%$ with their classical counterparts, confirming the accuracy and robustness of the proposed methods. 

For the upwind-biased scheme, a quantum equivalent of the classical \texttt{min/max} operation is introduced. 
This front-tracking technique enables on VQAs to recover local flow direction without measuring the full quantum register at every time step. 
By following the zero-crossings of the solution and reusing the sign information of the previous time step, a maximum of two circuit evaluations per zero-crossing and spatial dimension are required. 
The approach assumes initially known zero-crossing positions and a CFL number below unity to restrict the zero-crossing search to the adjacent spatial points. 
As characteristic of amplitude encoding, the number of shots needed to resolve the normalized amplitudes increases with the spatial resolution, which can be mitigated by resolving the sign with a prescribed tolerance. 

Future work includes shot-efficient sign estimation, the extension to higher-dimensional problems and higher-order convective schemes, and an assessment under realistic hardware noise. 
In addition, the single-ancilla block encoding have no penalty in the success probability, which naturally supports matrix preconditioning to reduce its condition number and thereby accelerate the convergence and broadening the applicability of VQAs to complex CFD scenarios. 
\vspace{-0.15cm}
\begin{acknowledgments}
This work and the research are supported by the \href{https://doi.org/10.3030/101080085}{European Union's Horizon Europe research and innovation program (HORIZON-CL4-2021-DIGITAL-EMERGING-02-10) under grant agreement No. 101080085 \textsc{QCFD}}. 
\end{acknowledgments}

\section*{Author Contributions}
\addcontentsline{toc}{section}{Author Contributions}
\textbf{Sergio~Bengoechea:} Conceptualization, Formal analysis, Investigation, Methodology, Software, Validation, Visualization, Writing - original draft, Writing - review \& editing. 
\textbf{Paul~Over:} Conceptualization, Formal analysis, Investigation, Methodology, Software, Validation, Visualization, Writing - original draft, Writing - review \& editing. 
\textbf{Alexios~Michailidis:} Supervision, Writing - original draft, Writing - review \& editing.
\textbf{Martin~Kiffner:} Funding acquisition, Project administration, Supervision, Resources, Writing - original draft, Writing - review \& editing.
\textbf{Thomas~Rung:} Funding acquisition, Project administration, Supervision, Resources, Writing - original draft, Writing - review \& editing. 
\vspace{-0.15cm}
\section*{Data availability}
\addcontentsline{toc}{section}{Data availability}
The data are available via \href{https://doi.org/10.25592/uhhfdm.22226}{doi.org/10.25592/uhhfdm.22226}.

\bibliography{apssamp}

\end{document}